\documentclass[11pt,a4paper]{article}

\usepackage[utf8]{inputenc}
\usepackage[T1]{fontenc}
\usepackage[margin=2.6cm]{geometry}
\usepackage{amsmath,amssymb,amsthm}
\usepackage{booktabs}
\usepackage{enumitem}
\usepackage{xcolor}
\usepackage[colorlinks=true,linkcolor=blue!60!black,citecolor=green!40!black,
  urlcolor=blue!60!black,bookmarksnumbered=true]{hyperref}
\usepackage[capitalise,noabbrev]{cleveref}
\usepackage{pgfplots}
\pgfplotsset{compat=1.18}
\definecolor{seriesA}{HTML}{257DE0}
\definecolor{seriesB}{HTML}{F47230}
\pgfplotsset{scaling/.style={width=0.49\textwidth, height=0.42\textwidth,
    log basis x=2, xlabel={$n$}, grid=major, grid style={gray!25},
    tick label style={font=\footnotesize}, label style={font=\footnotesize},
    legend style={font=\scriptsize, draw=none, at={(0.5,-0.2)}, anchor=north},
    legend cell align=left, every axis plot/.append style={thick}},
  enc/.style={dashed, mark=o, mark size=1.6pt, mark options={solid}},
  att/.style={solid, mark=*, mark size=1.6pt}}

\newcommand{\slopeEncTwoA}{1.30}
\newcommand{\slopeAttTwoA}{1.34}

\newcommand{\slopeEncThreeA}{1.54}
\newcommand{\slopeAttThreeA}{1.51}

\newcommand{\slopeTermsTwoB}{1.01}
\newcommand{\slopeColsTwoB}{0.86}
\newcommand{\slopeEncTwoB}{1.42}
\newcommand{\slopeAttTwoB}{1.50}
\newcommand{\maxNTwoB}{16384}
\newcommand{\slopeTermsThreeB}{1.03}
\newcommand{\slopeColsThreeB}{0.91}
\newcommand{\slopeEncThreeB}{1.33}
\newcommand{\slopeAttThreeB}{1.35}
\newcommand{\maxNThreeB}{4096}

\newcommand{\slopeColsTwoC}{0.85}

\newcommand{\slopeAttTwoC}{1.16}

\newcommand{\slopeColsThreeC}{1.00}

\newcommand{\slopeAttThreeC}{1.19}

\crefname{enumi}{step}{steps}
\newtheorem{proposition}{Proposition}
\newtheorem{lemma}[proposition]{Lemma}
\newtheorem{corollary}[proposition]{Corollary}
\theoremstyle{remark}
\newtheorem{remark}[proposition]{Remark}

\newcommand{\B}{\mathbb{F}_2}
\newcommand{\priv}{\mathit{priv}}
\newcommand{\pub}{\mathit{pub}}
\newcommand{\nc}{\bar c}
\newcommand{\vars}{\operatorname{var}}

\title{SAT-based Polly Cracker Schemes}
\author{Sebastian E. Schmittner\\[0.5ex]
  \normalsize European EPC Competence Center (EECC)\\
  \normalsize\texttt{sebastian.schmittner@eecc.de}}
\date{December 2026}

\begin{document}
\maketitle

\begin{abstract}
  A hard search problem for the private key need not make decryption hard. We
  show this for three families of public keys built from satisfiable formulas.
  In noise-free Polly Cracker encryption a ciphertext is a scalar message plus an
  element of the ideal generated by the public polynomials. Ideal membership alone
  gives no efficient attack. When the masking polynomial has a representation in a
  small public span of generator multiples, however, linear algebra recovers the
  message. A fixed span even gives a public linear functional that decrypts every
  ciphertext under the key.

  We apply this to the SAT-based Polly Cracker of Levy-dit-Vehel and
  Perret and to kryptoSAT, our 2015 Boolean scheme. For $m$ clauses of width $k$
  and tuples of length $\beta$, the attack on kryptoSAT needs at most
  $m^\beta 2^{(\beta-1)k}$ candidate products without knowing the tuples, so
  decryption takes polynomial time for fixed $k$ and $\beta$. A smaller, heuristic
  system recovered every tested ciphertext. At the 2015 benchmark parameters an
  optimized implementation takes seconds per bit, at a roughly constant multiple of the encryption time up
  to $n=2^{16}$. The scheme of Levy-dit-Vehel and Perret falls
  within seconds at its reported parameters.

  For Cho's equilibrium-SAT Methods~2--4 and their topology-induced counterparts,
  we prove polynomial-time plaintext recovery for every clause matrix
  rank, assuming exact counts and public group labels. Under rank conditions met in our
  experiments, the public equations also yield a working key. In their published
  forms, none of the three encryption schemes can protect confidential data.

  In the kryptoSAT identification protocol, read naively, one assignment-reveal
  round discloses a satisfying assignment, so a single
  signature almost always suffices for forgery. Even with hidden
  commitment slots the protocol is special sound but not zero-knowledge.
\end{abstract}

\tableofcontents

\section{Introduction}

In 2015 we proposed kryptoSAT~\cite{Schmittner2015}, a public key scheme that aimed ``to
fill the arsenal of post-quantum cryptography with some fresh ammunition'' by basing
encryption on the Boolean satisfiability problem (SAT). Its public key is a planted random
$k$-SAT formula and its private key a satisfying assignment. The kryptoSAT paper stated that it ``is the problem of deducing the private
from the public key that is NP-hard \ldots{} by construction'', and it explicitly left
open whether decrypting without the private key is hard. It invited the reader ``to
devise stronger attacks''. This paper answers that invitation, about ten years late.

The distinction is between finding a common zero of public polynomials and
recovering a constant from a linear combination of their multiples. A common zero
certifies that this constant is unique. We need not find the zero to compute the
constant. This observation connects kryptoSAT with two other SAT-based proposals in
which the ciphertexts look quite different.

In this paper we construct attacks on three published public key encryption schemes
built from satisfiable formulas: kryptoSAT~\cite{Schmittner2015}, the SAT-based Polly
Cracker of Levy-dit-Vehel and Perret~\cite{LevyPerret2003}, and Cho's equilibrium-SAT
schemes~\cite{Cho2025,Cho2026}. For each we prove that a passive attacker recovers the
plaintext of an honestly generated ciphertext in polynomial time, for kryptoSAT at
fixed clause width and tuple length. The proved bounds are upper bounds on security:
none of the three schemes, as specified, is more secure than the corresponding attack
allows. Practical variants of the attacks then decrypt at the published parameters
within seconds to a minute on a laptop. For practical use this means that none of
the three encryption schemes, in its published form, can protect confidential data,
and larger keys do not change this (\cref{sec:seclevel}). For Cho's schemes this
holds under the assumptions on the transmitted counts stated in \cref{sec:cho}.

The schemes of Levy-dit-Vehel and Perret and of Cho come with precise
specifications, concrete parameters and their own security analyses. This care is
what makes a precise analysis possible. Each proposal also contributes ideas that we
found instructive, such as balanced literal occurrences, sparse multipliers, count
encodings and structured planting. Our criticism is directed at the constructions
and their security arguments as published, not at the authors.

\paragraph{Outline.} \cref{sec:schemes} reviews the three schemes in a common
notation and with a common toy key, emphasising their structural similarity: each
publishes polynomials with a secret common zero, and each ciphertext is the plaintext
plus a combination of these polynomials. For kryptoSAT we also review the claim that
the scheme is homomorphic: it is algebraically homomorphic, but not compact. \cref{sec:attack} proves the main result, that a
bounded representation of the masking polynomial lets anyone decrypt by linear algebra,
and derives the attack on each scheme with its proved bounds. \cref{sec:experiments}
describes the implementations, the heuristics that make the attacks practical, and the
measured running times and their scaling, and estimates the key sizes a $128$-bit
security level would require. \cref{sec:sig} treats the identification and signature schemes of the 2015
paper, which are independent of the encryption. \cref{sec:outlook} collects open
directions: how multipliers and keys might be chosen, noise, and the choice of
predicate.

\paragraph{Contributions.}
\begin{enumerate}[leftmargin=*]
\item \emph{Bounded representations.} We place kryptoSAT in the Polly Cracker
  literature~\cite{FellowsKoblitz1994} (\cref{sec:then}) and state
  the degree-bounded Macaulay argument for exact ciphertexts in terms of a public span,
  not unrestricted ideal membership (\cref{sec:attack}). With a fixed candidate
  set the elimination can be done once per key (\cref{cor:public}).
\item \emph{kryptoSAT.} \cref{prop:struct} bounds the number of
  candidate products by $m^\beta 2^{(\beta-1)k}$ without identifying the
  encryptor's tuples. For fixed clause width $k$ this gives a polynomial-time
  algorithm for constant $\beta$ and a quasi-polynomial upper bound for the
  2015 suggestion $\beta\approx\log_2(m)/k$. A local heuristic decrypts the 2015
  benchmark in under a minute per bit in Python and within seconds in C++, and scales
  like encryption up to $n=2^{16}$
  (\cref{sec:exp-ks}). Independently of the attack, known results on planted SAT show
  that the 2015 key generation is flawed: no clause density makes the planted key both
  unique and hard to find (\cref{sec:scheme}).
\item \emph{Levy-dit-Vehel and Perret.} The multipliers of this Polly Cracker over
  $\mathbb{F}_q$ have constant degree, so decryption is polynomial. A candidate set
  suggested by the ciphertext support decrypts in seconds (\cref{sec:lp,sec:exp-lp}).
\item \emph{Equilibrium SAT.} For Cho's Methods~2--4~\cite{Cho2025} and the
  corresponding encodings of~\cite{Cho2026}, polynomial-time plaintext recovery
  requires no rank hypothesis (\cref{prop:cho-plain}). We assume that
  the literal counts are transmitted exactly and, for partitioned encryption,
  that the clause labels are public. Under separate rank conditions, met by every
  sampled key, the public equations also yield a working key (\cref{prop:cho}).
\item \emph{Identification and signatures.} Versions~2 and~3 of the kryptoSAT
  paper~\cite{Schmittner2015} add a zero-knowledge identification protocol and a
  Fiat--Shamir signature scheme derived from it. We state the protocol precisely,
  with signed literals and shuffled commitment slots, and show that it is special
  sound. Without the shuffle, as the 2015 text reads naively, a single
  assignment-reveal round discloses a satisfying assignment, so a single signature
  almost always suffices to forge further signatures (\cref{sec:sig-2015}). With the
  shuffle, the opened literals still disclose a witness-dependent selection profile,
  so the protocol is not zero-knowledge (\cref{prop:profile}), and the usual
  security argument for its signatures does not apply.
\end{enumerate}

\section{SAT-based encryption schemes}\label{sec:schemes}

The three schemes look different: kryptoSAT ciphertexts are Boolean functions in
algebraic normal form, those of Levy-dit-Vehel and Perret are polynomials over a prime
field, and Cho's are vectors of small literal counts. All three nevertheless follow
one pattern, the Polly Cracker construction of \cref{sec:then}: each clause is
turned into a polynomial that vanishes at the secret assignment, and a ciphertext is
the message plus a combination of these polynomials. We review each scheme in this
frame and illustrate it with the toy key of the 2015 paper~\cite{Schmittner2015},
\begin{equation}\label{eq:toy}
  \priv=(1,1,0,0,1,0,0),\qquad
  \pub=(\neg x_1\vee\neg x_2\vee\neg x_3)\wedge(\neg x_1\vee x_4\vee x_5)\wedge
  (x_1\vee x_6\vee x_7),
\end{equation}
which we carry through the attacks of \cref{sec:attack}. Realistic keys have
far more clauses per variable and far more variables.

\subsection{The Polly Cracker frame}\label{sec:then}

In the Polly Cracker framework of Fellows and
Koblitz~\cite{FellowsKoblitz1994}, as described by Albrecht et
al.~\cite{Albrecht2011}, the public key is a set of polynomials $f_1,\ldots,f_m$ over
a field $K$, derived from an NP-complete problem, the private key is a common zero
$z$, and a message $M\in K$ is encrypted as
\begin{equation}\label{eq:polly}
  c = M+\sum_{j=1}^m h_j f_j
\end{equation}
with random multipliers $h_j$. Decryption evaluates $c(z)=M$. The schemes below
differ in the ring, in the polynomial assigned to a clause, and in how the multipliers
are drawn:
\begin{center}
  \small
  \begin{tabular}{llll}
    \toprule
    scheme & ring & generator (degree) & multipliers\\
    \midrule
    kryptoSAT & Boolean ring & negated clause ($k$) & dense, on tuple mates\\
    Levy-dit-Vehel--Perret & $\mathbb{F}_q[x]$, $q\ge3$ & clause product ($3$) & sparse, quadratic\\
    equilibrium SAT & $\mathbb{Q}[z]$ & true literals minus $k$ ($1$) & $0$ or $1$\\
    \bottomrule
  \end{tabular}
\end{center}
In the last scheme the message is not added as a constant but encoded in a
perturbation of the count. \cref{sec:cho} shows how it still fits the frame.

Membership in the full ideal $(f_1,\ldots,f_m)$ is hard in general: over $\B$,
already for the constant $1$ it asks whether the formula is unsatisfiable. The attack
of \cref{sec:attack} instead uses that the multipliers have bounded degree or
bounded support.

In 2015 we independently rediscovered Polly Cracker, unaware of that construction
and its cryptanalysis. The oracle attack of the 2015 paper, too, exploits a previously
studied use of dishonest ciphertexts (\cref{sec:scheme,sec:prior}). This independence does
not extend to the planted-SAT literature. Krzakala, Mézard and
Zdeborová~\cite{KrzakalaMezardZdeborova2014} have been cited when discussing the distribution of signs
in key generation.

\subsection{kryptoSAT}\label{sec:scheme}

We recall kryptoSAT, the scheme of our 2015 paper~\cite{Schmittner2015}, in the notation
used there. The paper has three arXiv versions: v1 (29 July 2015), v2 (11 August 2015) and v3 (18 August 2015). The
encryption algorithm is the same in all three. The proof of concept~\cite{code} dates
from v1 and implements its basic construction, with the indexing deviation described
in \cref{sec:exp-ks}.
Version v2 adds the identification and signature schemes and a remark in the conclusion that
the scheme is perfectly homomorphic. Version v3 adds a section on homomorphic evaluation,
with an optional truncation of long monomials, and calls the scheme only somewhat
homomorphic. Where a statement depends on the version, we name it. Boolean
functions are written in algebraic normal form (ANF), i.e.\ as elements of the Boolean
ring $\B[x_1,\ldots,x_n]/(x_i^2+x_i)$, with $\oplus$ for addition.

\paragraph{Keys.} The private key $\priv\in\B^n$ is uniformly random. The public key
$\pub = \bigwedge_{j=1}^m c_j$ consists of $m$ random $k$-clauses
$c_j = \bigvee_{l=1}^{k}(x_{I(j,l)}\oplus s(j,l))$. The written algorithm draws $k$
distinct variables and random signs uniformly and rejects clauses with $c_j(\priv)=0$
(``naive planting''). It does not specify rejection of duplicate clauses. Both generators
in~\cite{code} redraw the signs on the same variables until the clause is satisfied.
The original C++ code then rejects duplicates in the same literal order, whereas the
Python model used in our experiments rejects duplicates up to permutation of the literals.
The command-line defaults are $k=3$, $m=5n$ and $n=2^{10}$. For larger keys v1 gives no figure, v2
suggests $n>2^{23}$, and v3 $n>2^{11}$, with $n>2^{14}$ ``more advisable''.

\paragraph{Encryption of a bit $y$.} Choose a random permutation $\sigma\in S_m$ and form
the $\alpha=m$ cyclic tuples $J(i,a)=\sigma(i+a-1)$, $a=1,\ldots,\beta$. The 2015 paper
requires $2\le\beta\ll\alpha$, and the proof of concept uses $\beta=3$. Here and below, arguments of $\sigma$ are taken modulo $m$ in
$\{1,\ldots,m\}$. The ciphertext is the ANF of
\begin{equation}\label{eq:enc}
  g = y \oplus \bigoplus_{i=1}^{\alpha}\bigoplus_{a=1}^{\beta} \nc_{J(i,a)}\, R_{i,a},
  \qquad
  \nc_j = 1\oplus c_j = \prod_{l=1}^{k}\bigl(x_{I(j,l)}\oplus s(j,l)\oplus 1\bigr),
\end{equation}
where $R_{i,a}$ is a random ANF over the variables of the other clauses of tuple $i$,
each monomial present with probability $1/2$. Decryption is $g(\priv)=y$, since
$\nc_j(\priv)=0$ for all $j$. All $\beta$ products in a tuple use the same pool of
at most $\beta k$ variables, so the ciphertext has at most $1+\alpha\,2^{\beta k}$
monomials. This is the size estimate $O(\alpha\,2^{\beta k})$ of~\cite{Schmittner2015}.
Expanding each product separately generates up to $2^k 2^{(\beta-1)k}$ terms, so
encryption takes $O(\alpha\beta\,2^{\beta k})$ monomial operations. For fixed $\beta$
and $k$ both quantities are linear in $\alpha$.

\paragraph{A Boolean Polly Cracker.} Equation~\eqref{eq:enc} is exactly~\eqref{eq:polly}
with $K=\B$, $f_j=\nc_j$, $z=\priv$, $M=y$ and $h_j$ the sum of all $R_{i,a}$
multiplying $\nc_j$. In the Boolean ring the ideal $(\nc_1,\ldots,\nc_m)$ is the ideal
of functions vanishing on all satisfying assignments, so Polly Cracker over $\B$ is
SAT-based by nature. Fellows and Koblitz already gave an instance over $\mathbb{F}_2$
based on circuit satisfiability (Example~2 of~\cite{FellowsKoblitz1994}). Consequently a ciphertext is constant on the set of satisfying
assignments of $\pub$, and \emph{every} satisfying assignment decrypts, not only
$\priv$. Naive planting at $m=5n$ leaves many of them: in our key generator about
$12\,\%$ of the variables can each be flipped without falsifying a clause, as predicted below.
Recovering a key therefore means finding any solution of the planted formula, not
$\priv$ itself.

\paragraph{Planted keys.} Naive planting biases every literal towards $\priv$: for
$k=3$, among the seven sign patterns a planted assignment satisfies, four make a
given literal true, so the literal agrees with $\priv$ with probability $4/7$ per
occurrence. At $m=5n$ the expected number of occurrences is $15$, but the actual
number varies. For illustration, with exactly $15$ independent signs the majority
vote errs with probability $\Pr[\mathrm{Bin}(15,4/7)\le 7]\approx0.286$, so the bias
gives information about individual bits of
$\priv$~\cite{AchlioptasJiaMoore2005,JiaMooreStrain2005} but does not by itself
reconstruct the key.

The proportion of individually flippable variables has a simple explanation under
independent naive planting. For a uniformly sampled planted clause of width three, a
given variable occurs with probability $3/n$. Conditional on occurrence, exactly one
of the seven satisfying sign patterns makes its literal the only true one. Flipping
this variable alone preserves satisfiability precisely when no clause has that
pattern on the variable. Thus for $m=5n$ the expected fraction of individually
flippable variables is
\[
  \left(1-\frac{3}{7n}\right)^{5n}\longrightarrow e^{-15/7}\approx 0.1173.
\]
For uniform sampling without replacement from $N=7\binom n3$ planted clauses,
the probability is $\binom{N-\binom{n-1}{2}}{5n}/\binom{N}{5n}$, with the same
limit. Each individual flip gives a distinct solution, but simultaneous flips
may falsify a clause, so the calculation does not imply exponentially many solutions.

\paragraph{Unique keys need easy densities.} All three versions of the 2015 paper
require $\priv$ to be ``(almost surely) the unique solution'' and take $m$ above the
critical value $m_c=\alpha_c(k)\,n$ for this purpose. The same calculation shows that
naive planting cannot produce a unique key at any constant density. For clauses of width $k$
and $m=\alpha n$ the expected number of individually flippable variables is about
$n\,e^{-\alpha k/(2^k-1)}$. It tends to zero only if $\alpha$ exceeds
$\frac{2^k-1}{k}\ln n$, which is $\frac73\ln n\approx16$ for $k=3$ and $n=2^{10}$.
An assignment $x$ at Hamming distance $d$ from $\priv$ falsifies a planted clause
exactly when the clause contains a flipped variable and carries the one of its
$2^k-1$ planted sign patterns that $x$ falsifies. For independently sampled clauses
the expected number of solutions other than $\priv$ is therefore
\[
  \sum_{d=1}^{n}\binom{n}{d}
  \left(1-\frac{1-\binom{n-d}{k}/\binom{n}{k}}{2^k-1}\right)^{m}.
\]
For small $d$ the $d$-th term is about $\bigl(n\,e^{-\alpha k/(2^k-1)}\bigr)^d/d!$,
and for large $d$ the clause factor outweighs $\binom nd$. Single flips dominate. For
$k=3$, $n=2^{10}$ and $\alpha=27$ the sum is $0.0097$, of which $0.0096$ comes from
$d=1$. By Markov's inequality a density of this order therefore also makes $\priv$
the only solution with high probability. This matches the threshold $p=\Theta(\log n/n^2)$ for a unique
solution that Motoki and Uehara found in the model where every
satisfied clause is included with probability $p$ (as reported by Flaxman~\cite{Flaxman2003}).
At such densities naive planting is easy. Plain local search finds a solution with high
probability once $\alpha>\frac76\ln n$~\cite{BulatovSkvortsov2015}, and above $C\ln n$
for a sufficiently large constant $C$ a majority vote over the literal signs alone
reconstructs $\priv$~\cite{CojaOghlan2007}. Their theorem is stated for uniformly
random satisfiable formulas and proved through the planted model, which is naive
planting. Earlier, Koutsoupias and Papadimitriou~\cite{KoutsoupiasPapadimitriou1992}
showed that greedy local search from a random assignment finds the planted assignment
when the number of clauses is quadratic in $n$.
Polynomial-time algorithms that succeed with high probability are known already for
$m\ge Cn$ with a sufficiently large constant
$C$~\cite{Flaxman2003,CojaOghlan2007}. The constants $C$ are
not explicit, so these theorems do not decide whether the benchmark $m=5n$ is easy.
Experiments suggest that it is. Barthel et al.~\cite{Barthel2002} observe that local search exploits the
average literal bias towards the planted assignment. For naive planting they place the
peak of the WalkSAT running time at $\alpha\approx5.1$, close to the 2015 benchmark,
and find that the maximal resolution time there grows only like $n^{1.58}$, with instances of
about $10^4$ variables solved easily.

The key generation of the 2015 scheme is therefore flawed. At constant density its keys
have many solutions, and every density that makes $\priv$ unique lies in a regime in
which planted instances are provably easy. No choice of $m$ removes this conflict, and
larger $k$ only postpones it, at an encryption cost of $2^{\beta k}$ per tuple. At the
benchmark density the instances are easy for local search in practice, although no
proof of this is known. Message passing at large clause-to-variable ratios has also
been studied~\cite{Altarelli2007}. A satisfying assignment would suffice both to decrypt and to act as
a witness in identification (\cref{sec:sig}). The 2015 hardness estimates were based
on MiniSat alone. We did not run a key-recovery experiment for kryptoSAT: the
ciphertext attack of \cref{sec:attack-ks} needs neither the bias nor a satisfying
assignment.

\paragraph{The 2015 security argument.} The kryptoSAT paper argued that the tuples can be identified
from the support of $g$, but that peeling off the summands requires ``polynomial long
division'', which ``does not work over finite fields such as $\B$''. It further argued that
the chaining of the tuples makes a brute-force search over the random functions
exponential in $\alpha$. To keep encryption polynomial while making that search
superpolynomial it suggests $\beta=\log_2(m)/k$. Since $\beta$ is an integer, we
use $\beta=\lceil\log_2(m)/k\rceil$ throughout. For $\alpha=m$ and fixed $k$ this
gives $O(m^2)$ ciphertext monomials but $O(m^2\log m)$ terms in the direct expansion.
The paper also proposes a fixed invertible linear map to diffuse the message bits
before encoding. Invertibility alone does not ensure diffusion (consider the identity),
and even one recovered encoded bit reveals a linear combination of message bits.
Against its oracle attack the paper introduces a ``proof of honest encryption'': the
receiver re-encrypts with a seed derived from the cleartext and a salt. As an
alternative it chains several keys, each copy of the bit being encrypted under its own
key.

\paragraph{Example.} For the toy key~\eqref{eq:toy} the negated clauses are
\[
  \nc_1=x_1x_2x_3,\qquad
  \nc_2=x_1(1\oplus x_4)(1\oplus x_5),\qquad
  \nc_3=(1\oplus x_1)(1\oplus x_6)(1\oplus x_7).
\]
The 2015 paper uses a single tuple of all three clauses ($\alpha=1$, $\beta=3$,
$J(1,a)=a$) and the random functions
\begin{align*}
  R_{1,1}&=x_4\oplus x_5\oplus x_6\oplus x_4x_5\oplus x_4x_6x_7\oplus x_5x_6x_7\oplus x_4x_5x_6x_7,\\
  R_{1,2}&=1\oplus x_2x_3\oplus x_6x_7\oplus x_2x_3x_6x_7,\qquad
  R_{1,3}=1\oplus x_4\oplus x_5\oplus x_2x_3\oplus x_4x_5,
\end{align*}
each over the variables of the other two clauses. The ciphertext of $y=0$ has $29$
monomials:
\begin{align*}
  g={}&1\oplus x_4\oplus x_5\oplus x_6\oplus x_7\oplus x_1x_6\oplus x_1x_7\oplus x_2x_3
  \oplus x_4x_5\oplus x_4x_6\oplus x_4x_7\oplus x_5x_6\oplus x_5x_7\oplus x_6x_7\\
  &\oplus x_1x_4x_6\oplus x_1x_4x_7\oplus x_1x_5x_6\oplus x_1x_5x_7\oplus x_2x_3x_6
  \oplus x_2x_3x_7\oplus x_4x_5x_6\oplus x_4x_5x_7\oplus x_4x_6x_7\\
  &\oplus x_5x_6x_7\oplus x_1x_2x_3x_7\oplus x_1x_4x_5x_6\oplus x_1x_4x_5x_7
  \oplus x_2x_3x_6x_7\oplus x_4x_5x_6x_7.
\end{align*}
Its constant term is $1$, yet $g(\priv)=0$. The assignment $(1,0,0,0,1,0,0)$ also
satisfies $\pub$ and also decrypts $g$ to $0$.

\paragraph{Homomorphic evaluation.} The conclusion of v2 calls the scheme
``perfectly homomorphic''. A section of v3 calls it fully homomorphic: Alice encrypts
$x\in\B^n$ bitwise into $c=(c_1,\ldots,c_n)$, a third party evaluates $f\circ c$ for
any $f$, and Alice decrypts $(f\circ c)(\priv)=f(x)$. The same section notes that
evaluation lengthens the ciphertext, $|c_i\oplus c_j|\le|c_i|+|c_j|$ and
$|c_ic_j|\le|c_i|\,|c_j|$ terms, proposes to discard monomials longer than a bound $L$,
and concludes that the scheme is ``only somewhat homomorphic''.

In current terminology kryptoSAT is \emph{algebraically homomorphic}, i.e.\
homomorphic for both ring operations~\cite{ArmknechtSadeghi2008}, but not
\emph{compact}. The correctness part of the 2015 claim holds, and more generally than
stated. Evaluation at $\priv$ is a ring homomorphism from the Boolean ring to $\B$, so the XOR and the
product of two ciphertexts are exact ciphertexts of the XOR and the AND of the
plaintexts, with multipliers in the ideal and without noise. Every Boolean circuit
can therefore be evaluated correctly, at any depth. This is a property of every
noise-free Polly Cracker: evaluation at $z$ is a ring homomorphism, so the scheme of
\cref{sec:lp-scheme} supports addition and multiplication over $\mathbb{F}_q$
in the same way.

What fails is compactness, which the standard definition of fully homomorphic
encryption~\cite{Gentry2009} requires: the size of an evaluated ciphertext must be bounded
independently of the circuit. Here the degree of a product is up to the sum of the degrees. After
$r$ levels of binary multiplication a fresh ciphertext of degree at most $\beta k$ has
become one of degree at most $2^r\beta k$, with up to
$\sum_{i\le 2^r\beta k}\binom ni$ terms. The size stays polynomial for constant
multiplicative depth only, and an ANF can have up to $2^n$ terms. Efficiently, the
scheme is thus only somewhat homomorphic, as v3 concluded. Its depth is
limited by the size, not by noise. The truncation of
v3 does not change this: it discards terms that need not vanish at $\priv$ and so
introduces decryption errors (\cref{sec:attack-ks}). Homomorphism also implies
malleability, so the scheme cannot be secure against adaptive chosen-ciphertext
attacks. The 2015 paper already notes that the evaluating party must be trusted.
Albrecht et al.~\cite{Albrecht2011} show more generally that noise-free Polly
Cracker constructions cannot combine IND-CPA security and additive homomorphism under
their conditions (\cref{sec:prior}). \cref{sec:attack-ks} shows that
homomorphically evaluated ciphertexts of constant depth are decrypted by the same
attack as fresh ones.

\subsection{The SAT-based Polly Cracker of Levy-dit-Vehel and Perret}\label{sec:lp-scheme}

\paragraph{The scheme.} Levy-dit-Vehel and Perret~\cite{LevyPerret2003}
proposed a Polly Cracker over $\mathbb{F}_q$ based on \emph{doubly-balanced} 3-SAT,
with a target of about $3m/(2n)$ occurrences per literal. A clause becomes the degree-$3$
polynomial obtained by replacing a positive literal $x$ with $x-T$ and a negative
literal with $x-F$, for two public field elements $T,F$, and replacing disjunction by
multiplication. They require $q\ge 3$ and $T,F\neq 0$, which makes every
clause polynomial have exactly eight monomials. The Boolean point $q=2$, $T=1$, $F=0$
is therefore outside their scheme, but the clause polynomials have the same shape. The secret is an assignment
$y\in\{T,F\}^n$. The generator discards clauses falsified by $y$, but the report does not
specify how to preserve the balance under rejection. Hirsch's \texttt{hgen2} additionally
forbids two clauses to share two literals. A typical choice is $m=3.5n$. To encrypt
$M\in\mathbb{F}_q$, the sender selects $m'$ clauses. The authors recommend
$1/4\le m'/m\le 1/2$, typically $m'/m=1/3$. Each selected clause
polynomial is multiplied by its own random quadratic polynomial with about $\lg n$ or
$\sqrt n$ terms, and the ciphertext is the sum of these products plus $M$, a polynomial
of degree at most~$5$. Decryption evaluates it at $y$. In the frame
of~\eqref{eq:polly} the generators are the clause polynomials and the multipliers are
sparse quadratic polynomials, zero for the clauses not selected.

\paragraph{The security claims.} Their security analysis has two parts.
Against key recovery, Faugère's F4 algorithm fails to compute a Gröbner basis
of the public system at $n=100$, $m=350$, because the matrices become too
large. For message recovery the report discusses two attacks attributed to Geiselmann
and Steinwandt. The authors consider the first,
which assumes a small set of possible public monomials, inapplicable to their scheme
and test the characteristic-term attack in detail. With all clauses used, it determines the
constant coefficients of only about 25--40\,\% of the multipliers, and they consider
it ``completely infeasible'' when $m'<m$. They
conclude that they reached ``some kind of (computational) security'' with a Polly
Cracker scheme. The 2004 chapter abstract~\cite{LevyPerret2004} additionally
highlights resistance to intelligent linear algebra attacks. A test whether the
ciphertext minus a constant lies in a bounded span of products is not among the
attacks analysed in the report. \cref{sec:lp} shows that this test decrypts.

\paragraph{Example.} Take $q=5$, $T=1$ and $F=4=-1$. The toy key~\eqref{eq:toy}
becomes the secret $y$ with $y_v=1$ for $v\in\{1,2,5\}$ and $y_v=-1$ otherwise, and the clause
polynomials are
\[
  p_1=(x_1+1)(x_2+1)(x_3+1),\ \
  p_2=(x_1+1)(x_4-1)(x_5-1),\ \
  p_3=(x_1-1)(x_6-1)(x_7-1),
\]
each with eight monomials and vanishing at $y$. To encrypt $M=2$ the sender selects
$p_1$ and $p_3$ with the multipliers $h_1=x_4x_6+3$ and $h_3=2x_2x_5$. The
ciphertext $c=2+h_1p_1+h_3p_3$ has $23$ terms,
\begin{align*}
  c={}&2x_1x_2x_5x_6x_7+x_1x_2x_3x_4x_6+3x_2x_5x_6x_7+x_2x_3x_4x_6+x_1x_3x_4x_6
  +3x_1x_2x_5x_7\\
  &+3x_1x_2x_5x_6+x_1x_2x_4x_6+x_3x_4x_6+2x_2x_5x_7+2x_2x_5x_6+x_2x_4x_6+x_1x_4x_6\\
  &+2x_1x_2x_5+3x_1x_2x_3+x_4x_6+3x_2x_5+3x_2x_3+3x_1x_3+3x_1x_2+3x_3+3x_2+3x_1,
\end{align*}
and $c(y)=2$. Its constant term is $2+3\cdot1=0$: as in kryptoSAT, the constant term
of the ciphertext need not be the message.

\subsection{Equilibrium SAT}\label{sec:cho}

Cho~\cite{Cho2025} cites kryptoSAT as the example of a public key scheme whose
decryption hardness ``was not proven'' and, to address this gap, proposes a
SAT-based scheme with fast encryption, small integers and a very small private key. The scheme is also the subject of a Korean patent and an
international application~\cite{ChoPatent2025}. It changes both the clause and the
ciphertext.

\paragraph{Notation.} For this scheme we follow Cho's notation where possible, which
differs from that of the other two schemes: $m$ is the number of
uses of each literal, $k$ is half the even clause width ($2k+1$ is the odd width of Method~4), $e$ is the number of sampled
clauses, $b$ is the number of plaintext bits per block and $q$ the number of bits per
transmitted count. We write $a_v$ and $\bar a_v$ for the counts of the literals $x_v$
and $\neg x_v$, and $\Lambda z=r$ for the public linear system.

\paragraph{The scheme.} The private key is $x\in\B^n$. Each of the $2n$ literals is
used $m$ times. The $2mn$ literal occurrences are split into those that are true and
those that are false under $x$, and the key generator repeatedly draws $k$ true and $k$
false occurrences on $2k$ distinct variables. The public key consists of the resulting
$mn/k$ clauses of length $2k$, each with \emph{exactly} $k$ true literals (an
``equilibrium'' clause). To encrypt, the sender draws $e$ clauses at random and counts,
for every variable $v$, the occurrences $a_v$ of $x_v$ and $\bar a_v$ of $\neg x_v$ among
them (the ``literal spectrum''), each recorded in $q$ bits. Decryption computes the ``satisfiability measure''
\[
  \mu_x(a,\bar a)=\sum_{v=1}^n \bigl(a_v x_v+\bar a_v(1-x_v)\bigr),
\]
the number of true literal occurrences, which is $ke$ for an untouched spectrum. The
paper announces a Method~1 but does not specify it. In Method~2 the sender encodes
$1$ by swapping $a_v$ and $\bar a_v$ for a variable with $a_v=\bar a_v$, which changes nothing,
and $0$ by swapping them for a variable with $a_v\neq \bar a_v$, which moves $\mu_x$ away
from $ke$. Method~3 encodes $p<2^b$ by swapping a variable with $|a_v-\bar a_v|=p$ and
decrypts $|\mu_x-ke|$. Method~4 uses clauses of length $2k+1$ with $k$ or $k+1$ true
literals, published as two separate groups. The sender takes $p$ clauses from the first
group and $e-p$ from the second, and $\mu_x=kp+(k+1)(e-p)$ reveals $p$. The proposed
parameters are $m=20$, $q=4$ and $n\in\{512,1024\}$, with clause length $4$,
$b=4$ and $e=0.3\,mn/k$ (Method~3), and clause length $5$ with $b=10$ and $e=2^{10}$
(Method~4).

\paragraph{Exact counts.} We model a ciphertext by its exact integer counts. With
$q=4$ bits a count can take the values $0,\ldots,15$, whereas a literal occurs in up
to $m=20$ clauses. Cho~\cite{Cho2025} does not specify what happens when a count does
not fit. For uniformly sampled clauses at the proposed Method~3 parameters, before
the message is encoded, some count reaches $16$ in about $0.5\,\%$ of the spectra at
$n=512$ and $1.1\,\%$ at $n=1024$ (hypergeometric tail per literal, treating the
$2n$ literals as independent). The follow-up
paper~\cite{Cho2026} resamples such spectra (\cref{sec:cho-tbl}). Our
results concern spectra that are transmitted without loss, which includes every
spectrum under that rejection rule. How a truncating encoding of the 2025 paper
would behave is outside our analysis.

\paragraph{What is new.} Compared with Polly Cracker and kryptoSAT the scheme
introduces three ideas.
\begin{enumerate}[leftmargin=*]
\item \emph{A balanced clause predicate.} At even width every clause has as many true
  as false literals. Equal frequencies of complementary literals eliminate the
  marginal $4/7$ bias of naive planting (\cref{sec:scheme}), but the signs within
  a clause remain correlated with the planted assignment. Levy-dit-Vehel and
  Perret balanced the literal counts as well, but kept the disjunction.
\item \emph{A ciphertext that is a count.} A ciphertext is not a sum of products with
  random multipliers but a vector of $2n$ small integers, obtained by sampling and
  counting. Cho counts $\binom{mn/k}{e}$ possible spectra at even width. This counts
  clause subsets and only bounds the number of spectra from above: distinct subsets
  can have the same literal counts.
\item \emph{The message as a controlled perturbation.} The message is not added as a
  constant. In Method~2 a swap either leaves the measure unchanged or moves it by
  some nonzero amount. In Method~3 it moves the measure by a prescribed absolute
  amount. In Method~4 the composition of the sample determines the measure.
\end{enumerate}
Despite these differences the scheme fits the frame of~\eqref{eq:polly}. The number
of true literals of a clause is an affine function $\ell_j$ of the assignment, and
$f_j=\ell_j-k$ vanishes at $x$. Before the message is encoded, the spectrum of the
selected clauses $E$, read as an affine polynomial, is $ke+\sum_{j\in E}f_j$: a
ciphertext of the constant $ke$ with multipliers in $\{0,1\}$.
\cref{sec:cho-attack} makes this precise and shows that the swap leaves the
message recoverable.

\paragraph{Example.} The equilibrium generator produces different clauses from the
toy key~\eqref{eq:toy}, but we keep its secret $x=(1,1,0,0,1,0,0)$. With $k=2$ (width
$4$) and $m=2$ uses of each literal it may output the $mn/k=7$ clauses
\begin{gather*}
  d_1=\neg x_1\vee\neg x_2\vee\neg x_3\vee\neg x_6,\quad
  d_2=x_1\vee x_2\vee\neg x_5\vee x_7,\quad
  d_3=x_1\vee x_3\vee x_5\vee x_6,\\
  d_4=\neg x_1\vee x_4\vee x_5\vee\neg x_7,\quad
  d_5=x_2\vee x_3\vee x_4\vee\neg x_7,\quad
  d_6=\neg x_2\vee\neg x_4\vee\neg x_6\vee x_7,\\
  d_7=\neg x_3\vee\neg x_4\vee\neg x_5\vee x_6,
\end{gather*}
each with exactly two true literals under $x$. To encrypt one bit by Method~2 the
sender draws $e=3$ clauses, say $d_1,d_2,d_3$, and counts the literal spectrum
$a=(2,1,1,0,1,1,1)$, $\bar a=(1,1,1,0,1,1,0)$, so the measure is $\mu_x=6=ke$. The
ciphertext is the spectrum after one swap, i.e.\ $2n=14$ counts of $q$ bits each. For
the bit $1$ the sender swaps the counts of a variable with $a_v=\bar a_v$, say $x_2$.
This leaves the spectrum unchanged, and the ciphertext is
\[
  (a,\bar a)=\bigl((2,1,1,0,1,1,1),\,(1,1,1,0,1,1,0)\bigr),\qquad \mu_x=6=ke.
\]
For the bit $0$ the sender swaps the counts of $x_7$, where $a_7\ne\bar a_7$. The
ciphertext is
\[
  (a,\bar a)=\bigl((2,1,1,0,1,1,0),\,(1,1,1,0,1,1,1)\bigr),\qquad \mu_x=7\ne ke.
\]
With $q=4$ each ciphertext takes $56$ bits. As affine polynomials in the sense of
\cref{sec:cho-plain} the two ciphertexts read $5+z_1+z_7$ and $6+z_1-z_7$.

\subsubsection{The topology-induced variant}\label{sec:cho-tbl}

A follow-up~\cite{Cho2026} retains the equilibrium predicate but uses a structured
key distribution intended to exclude easy instances. The literals true under $x$
are arranged at random on a torus with $r$
levels and $r'$ columns, $n=rr'$ (a ``toroidal binomial lattice'', which the source
combines with a Hamiltonian-cycle structure). We write $D(l,i)$ for the
literal at level $l$ and column $i$. Node $(l,i)$ gives the two clauses
$D(l,i)\vee\neg D(l+1,i)$ and $D(l,i)\vee\neg D(l+1,i+1)$, each with exactly one true
literal. ``Modular stride encapsulation'' extends every clause to the width $w$ (called
$k$ in~\cite{Cho2026}) by $w-2$ literals drawn from columns at a fixed stride. For odd
$w$ one clause of the node gets $\lceil w/2\rceil$ true literals and the other
$\lfloor w/2\rfloor$, and for even $w$ both get $w/2$. The public key combines $t$ such
lattices and has $2tn$ clauses. The source describes a lattice and its dual with
complementary dominant literal sets. Our model builds the $t$ lattices alternately
from the true and the false literals, which is our reading for $t>2$.
The encryption methods are those of \cref{sec:cho}: single-bit and unpartitioned
encryption (Methods~2 and~3) for even $w$, and partitioned encryption with the two
clause groups (Method~4) for odd $w$. The representative parameters are $w=5$,
$t=4$, Method~4 with $b=10$, and $n\in\{256,512\}$. The sender resamples the clause
set if any count fails to fit in $q$ bits, restricting counts to $0,\ldots,15$ for
$q=4$. This changes the distribution but not the identities in
\cref{prop:cho-plain}.

The partitioned method requires the sender to distinguish the two groups. The key
generation procedure in~\cite{Cho2026} randomizes clause order without specifying
whether the labels are retained and published. We assume that the partition is
public, as required for the stated public sampling procedure. An unlabelled odd-width
formula alone does not specify the right-hand sides used in our argument.

\subsection{Related work}\label{sec:prior}

\paragraph{Attacks on Polly Cracker.} For the early objections of Barkee et al.\ to Gröbner-basis
cryptography see the historical account in~\cite{Albrecht2011}. The relevant point here is a bound on the \emph{representation},
not just on the ciphertext degree. In the notation of Theorem~6 of~\cite{Albrecht2011},
which works in an ordinary polynomial ring,
suppose $h-(h\bmod I)=\sum_i h_i f_i$ with $\deg(h_i f_i)\le D$. Then the difference
lies in the column span of the degree-$D$ Macaulay matrix, whose columns are the
monomial multiples $t f_i$ of degree at most $D$. Gaussian elimination tests membership
in this span without computing a full Gröbner basis (Albrecht et al.\ trace this
connection to Lazard). Cancellation can make $\deg h$ smaller than the required $D$.
The step from $\deg(h_if_i)\le D$ to $\deg(tf_i)\le D$ for every monomial $t$
of $h_i$ uses that the ring has no zero divisors. It fails in the Boolean ring,
where $(x\oplus y)(1\oplus xy)=x\oplus y$ although $x(1\oplus xy)$ has degree two.
\cref{sec:attack} therefore bounds the degrees of the multipliers, not of
the products.
Albrecht et al.\ attribute Theorem~6 to Dickenstein et al.
We need only the elementary span argument, not a general algorithm for unmixed ideals.

The abstract of Steinwandt and Geiselmann~\cite{SteinwandtGeiselmann2002} reports
key recovery from the decryptions of $n$ non-adaptively chosen fake ciphertexts.
The 2015 oracle attack also uses dishonest ciphertexts but substitutes one literal
and reads a single correctness bit, adaptively. The abstract
of~\cite{SteinwandtGeiselmannEndsuleit2002} describes a timing attack and weaknesses
of encryption that can reveal the key at parameters from~\cite{Koblitz1998}.

Albrecht et al.~\cite{Albrecht2011} study a symmetric noise-free Polly Cracker with
bounded CPA security. Their obstruction to obtaining both IND-CPA security and additive
homomorphism by algebraic transformations requires, among other conditions, that
ciphertexts be computationally indistinguishable from uniform bounded-degree
polynomials. Sparse kryptoSAT ciphertexts need not meet that condition. The direct
argument in \cref{sec:attack} needs no such assumption. Their noisy construction
supports somewhat homomorphic evaluation and achieves IND-CPA security under their
weak ideal membership with noise (WIMN) assumption and parameter restrictions,
including odd characteristic.

\paragraph{Planted SAT and key generation.} A large literature studies how to
generate satisfiable formulas whose planted solution is hard to find, and how to base
public key encryption on related local functions. This concerns the key generator, not
the encryption. The attacks of \cref{sec:attack} need only a common zero of the public
equations and work for any key distribution, so a better generator would not prevent
them. We use this literature in \cref{sec:scheme} to assess the 2015 key generator and
summarise it, as a requirement for any future scheme, in the outlook (\cref{sec:keys}).

\paragraph{Other SAT-flavoured proposals.} Besides Cho's schemes (\cref{sec:cho}),
several proposals use SAT or Boolean functions without being Polly Cracker schemes.
Ahmad and Rushdi~\cite{AhmadRushdi2018} encrypt with ``big''
Boolean functions. Huang, Jiang, Peng and Pan~\cite{Huang2024} define a semiring, show that
$3$-SAT reduces in polynomial time to quadratic systems over it, and propose a key
exchange whose security rests on a circulant matrix action problem over that
semiring. Kwala, Mishra and
Kant~\cite{Kwala2025} propose a Boolean-semiring key exchange and state that their
equations are equivalent to $3$-SAT and hence NP-complete (their Corollary~1).
They leave a proof from a standard assumption to future work. We have not analysed
either key exchange (\cref{sec:scope}). In general, a worst-case complexity result
does not by itself establish security on generated keys.
We are not aware of earlier published cryptanalysis of kryptoSAT or Cho's schemes.

\section{Decryption by bounded representations}\label{sec:attack}

We state the attack for a general noise-free Polly Cracker and then specialise it to
each of the three schemes. The propositions and corollaries of this section are
proved for the schemes as specified, and each is an upper bound on their security: no
parameter choice makes a scheme harder to decrypt than the corresponding attack. \cref{sec:experiments}
turns these bounds into practical attacks. Let $K$ be a field and let $A$ be either the polynomial ring
$K[x_1,\ldots,x_n]$ or, for $K=\B$, the Boolean ring. Let $f_1,\ldots,f_m\in A$ have a
common zero $z\in K^n$. A ciphertext $c$ of a message $M\in K$ is \emph{exact} if
$c=M+\sum_j h_jf_j$ for some $h_j\in A$. Then $c(z)=M$. For a set $S$ of pairs $(j,t)$
of an index and a monomial let
\[
  V_S = \operatorname{span}_{K}\{\, t\, f_j \;:\; (j,t)\in S \,\}.
\]

\begin{lemma}[uniqueness]\label{lem:one}
  For every $S$, every element of $V_S$ vanishes at $z$. In particular $V_S$ contains
  no non-zero constant, and for every $c$ there is at most one constant $M$ with
  $c-M\in V_S$.
\end{lemma}
\begin{proof}
  $(t\,f_j)(z)=0$, and evaluation at $z$ is $K$-linear. If $c-M$ and $c-M'$ lie in
  $V_S$, then so does the constant $M'-M$, which vanishes at $z$.
\end{proof}

\begin{proposition}[bounded representation]\label{prop:decide}
  Let $c=M+\sum_j h_jf_j$ be exact and let
  $S^*=\{(j,t) : t\in\operatorname{supp}h_j\}$. If $S\supseteq S^*$, then
  $c-M\in V_S$. Conversely, for \emph{any} $S$, if $c-M'\in V_S$ for a constant $M'$,
  then $M'=M$.
\end{proposition}
\begin{proof}
  $c-M=\sum_j h_jf_j$ is a linear combination of the $t\,f_j$ with $(j,t)\in S^*$. For
  the converse, $c-M'$ vanishes at $z$ by \cref{lem:one}, so $M'=c(z)=M$.
\end{proof}

We test membership in the linear subspace $V_S$ of the ideal $I=(f_1,\ldots,f_m)$,
not in $I$ itself. For example, if $n\ge2$, $f_1=x_1$ and $S=\{(1,1)\}$, then
$x_1x_2\in I$ but $x_1x_2\notin V_S$, in both choices of $A$. A representation
supported on $S$ certifies ideal membership, but failure to find one does not
certify non-membership. If $S$ contains all pairs $(j,t)$, then $V_S=I$. In the
Boolean ring this $S$ is finite, but it has $m2^n$ elements. The attack relies on
the fact that a polynomial-size $S$ already contains $S^*$ (\cref{cor:generic}).

For finite $S$ we use Gaussian elimination, with columns $t\,f_j$ and rows indexed by
monomials. Fix a graded monomial order, bring the columns to echelon form and reduce
$c$. No element of $V_S$ has leading monomial $1$, because it would be a non-zero
constant, so constants are already reduced: $c-M'\in V_S$ for a constant $M'$ if and
only if the remainder of $c$ is a constant, and that constant is $M'$. On an exact
ciphertext the converse part of \cref{prop:decide} says that a returned
message is correct. The algorithm either decides correctly or reports failure, namely
when the remainder is not constant. Over $\B$ the message is a bit $y$, and the test
reads: $y=0$ if $g\in V_S$, $y=1$ if $g\oplus 1\in V_S$. A ciphertext that is not exact
need not satisfy $c(z)=M$, and the guarantee stops there (\cref{sec:attack-ks}).

\begin{corollary}[public decryption functional]\label{cor:public}
  Suppose a fixed finite public set $S$ satisfies $c-M\in V_S$ for every encryption
  of every message under a given key. On the coefficient space spanned by $1$ and
  the monomials occurring in the candidate products, one can compute a linear
  functional $\lambda$ from the public data alone such that $\lambda(c)=M$ for
  every such ciphertext.
\end{corollary}
\begin{proof}
  By \cref{lem:one}, $K\cdot1+V_S$ is a direct sum. The projection
  $M\cdot1+v\mapsto M$ therefore extends to the ambient coefficient space.
  Solving $\lambda(1)=1$ and $\lambda(t f_j)=0$ for $(j,t)\in S$ gives one such
  extension. This elimination is performed once per key, and each subsequent decryption
  is a scalar product. The extension need not agree with evaluation at $z$ outside
  the direct sum.
\end{proof}

\begin{corollary}[generic attack]\label{cor:generic}
  Suppose every multiplier has degree at most $d$ and every generator degree at most
  $e$. Then $S_d=\{(j,t) : 1\le j\le m,\ \deg t\le d\}$ contains $S^*$. It has
  $N\le m\binom{n+d}{d}$ columns and the matrix has at most
  $R\le\binom{n+d+e}{d+e}$ rows. In the Boolean ring the binomials become
  $\sum_{i\le d}\binom{n}{i}$ and $\sum_{i\le d+e}\binom{n}{i}$. Elimination takes
  $O(NR\min(N,R))$ field operations, which is polynomial in $n$ and $m$ for constant
  $d$ and $e$.
\end{corollary}

This is a Macaulay matrix with product degrees bounded by $d+e$, as in Lazard's
reduction of Gröbner basis computation to Macaulay matrices, as recalled in~\cite{Albrecht2011}. The public bound $d$ concerns a
representation of $c-M$, not the degree of $c$: high-degree terms of different
products may cancel. The bound on $d$ controls the number of columns, whereas the
row bound also uses $e$. More generally, for explicit candidate products and an
explicit ciphertext one need only index the monomials occurring in them and $1$.
Elimination then takes polynomially many field operations in the total size of these
coefficient lists. This estimate does not include expanding succinct inputs or bound
the bit cost of field arithmetic.

\paragraph{Public multiplier spaces.} Suppose $h_j$ belongs to a finite-dimensional
$K$-linear space $H_j\subseteq A$ with public basis $B_j$. Expanding each $h_j$ in
that basis gives
\[
  c-M\in \sum_{j=1}^m H_j f_j
  =\operatorname{span}_K\{b f_j:1\le j\le m,\ b\in B_j\}.
\]
There are $\sum_j\dim H_j$ indexed columns before removing zero or dependent
columns. Each vanishes at $z$, so the proof of \cref{cor:public} applies
unchanged. A monomial basis gives precisely the formulation with pairs $(j,t)$.
A general space, such as $\operatorname{span}_K\{x_1+x_2\}$, need not have such a
basis. Taking all monomials of degree at most $d$ gives \cref{cor:generic}.
The degree bounds on both multipliers and generators suffice for polynomially many
field operations when fixed. The number of columns alone does not measure the cost
of forming and reducing the matrix.

\subsection{Attack on kryptoSAT}\label{sec:attack-ks}

Here $K=\B$, $A$ is the Boolean ring, $f_j=\nc_j$, $e=k$, $z=\priv$ and $M=y$. The
multiplier of $\nc_j$ is $h_j=\bigoplus_{J(i,a)=j}R_{i,a}$, so
$S^*\subseteq\{(J(i,a),t) : t\in\operatorname{supp}R_{i,a}\}$, and any $S$ containing
the latter set decides $y$. Throughout, a monomial is identified with its set of
variables, and $\vars(c_j)$ denotes the variables of clause $c_j$.

\begin{remark}[Why non-divisibility does not help]
  The 2015 argument targeted a greedy reduction that peels off one summand at a time,
  where ``collisions'' between terms of different summands make the choice ambiguous.
  Linear algebra determines the message without resolving which summands were used.
  Collisions can obscure the choice of $S$, but do not affect the existence of a
  solution for $S\supseteq S^*$. Chaining the tuples may correlate the coefficients
  but leaves the system linear.
\end{remark}

\paragraph{Generic bound.} Each $R_{i,a}$ is an ANF in at most $(\beta-1)k$ variables,
so \cref{cor:generic} applies with $d=(\beta-1)k$ and $d+e=\beta k$:
the resulting matrix decides every fresh encryption. In the Boolean ring the columns can be
thinned further. A positive literal $x$ of $c_j$ contributes the factor $x\oplus 1$,
and $x(x\oplus 1)=0$. A negative literal contributes $x$, and $x\cdot x=x$. So
$t\,\nc_j$ is either zero or equal to $t'\,\nc_j$ with $t'=t\setminus\vars(c_j)$, and
it suffices to take $t$ disjoint from $\vars(c_j)$. At the example parameters
($n=1024$, $m=5n$, $k=3$, $\beta=3$) this still leaves about $2^{63}$ columns.

\paragraph{Tuple-free bound.} Each $R_{i,a}$ uses variables from at most $\beta-1$
other clauses. We can exploit this restriction without knowing the tuples.

\begin{proposition}[tuple-free candidate set]\label{prop:struct}
  Write $[m]=\{1,\ldots,m\}$ and suppose $1\le\beta\le m$. Define
  \[
    S_{\mathrm{str}}=\bigcup_{j\in[m]}\ \bigcup_{\substack{B\subseteq[m]\setminus\{j\}\\ |B|=\beta-1}}
    \Bigl\{(j,t):t\subseteq\textstyle\bigcup_{b\in B}\vars(c_b)\Bigr\}.
  \]
  For every tuple family with distinct indices within each tuple, $S_{\mathrm{str}}$
  contains all pairs $(J(i,a),t)$ with $t\in\operatorname{supp}R_{i,a}$ in
  \eqref{eq:enc}. For the proof-of-concept variant of \cref{sec:exp-ks},
  the same inclusion holds with $J(i,a)$ replaced by $\sigma(i+\beta)$ (cyclic
  indices), provided $\beta<m$. Moreover
  \[
    |S_{\mathrm{str}}|\le m\binom{m-1}{\beta-1}2^{(\beta-1)k}
    \le \frac{m^{\beta}\,2^{(\beta-1)k}}{(\beta-1)!}.
  \]
\end{proposition}
\begin{proof}
  The clause indices of a tuple are distinct, and $R_{i,a}$ is an ANF over the variables of
  the $\beta-1$ clauses $J(i,b)$, $b\neq a$, none of which is $J(i,a)$. In the
  proof-of-concept variant the factor $\nc_{\sigma(i+\beta)}$ lies outside the window,
  and $R_{i,a}$ is an ANF over the variables of $\beta-1$ window positions. For the
  count, there are $m$ choices of $j$, at most $\binom{m-1}{\beta-1}$ sets of mates, and
  at most $2^{(\beta-1)k}$ monomials over the union of their variables.
\end{proof}

For $m=\Theta(n)$, as in the 2015 parameters, the exponent of the column count
drops from $(\beta-1)k+1$ in $n$ to $\beta$ in $m$. The rows are monomials
over the variables of $\beta$ clauses, at most $\binom{m}{\beta}2^{\beta k}$ of them, so
by the same elimination bound the attack is polynomial for every constant $\beta$ and
$k$ without any tuple recovery. For $n=1024$, $\alpha=m=5n$ and $k=3$, we give
column counts or upper bounds rounded to the nearest power of two:
\begin{center}
  \begin{tabular}{rrrr}
    \toprule
    $\beta$ & generic count & tuple-free bound & local bound (tuples known)\\
    \midrule
    2 & $2^{40}$ & $2^{28}$ & $2^{16}$\\
    3 & $2^{63}$ & $2^{42}$ & $2^{20}$\\
    4 & $2^{84}$ & $2^{56}$ & $2^{23}$\\
    \bottomrule
  \end{tabular}
\end{center}
The generic count is $m\sum_{i=0}^{(\beta-1)k}\binom{n}{i}$ before removing overlaps.
The tuple-free bound counts candidate pairs with multiplicity across different sets
of mates. For fixed $k$ and $\beta=\lceil\log_2(m)/k\rceil$ it is still at most
$m^\beta 2^{(\beta-1)k}=2^{O(\log^2 m)}$ (paragraph ``Logarithmic tuple length'' below).

\paragraph{Local candidates.} If the tuples of~\eqref{eq:enc} are known, it suffices
to include all monomials on the variables of the mates of each occurrence:
\[
  S_{\mathrm{loc}} = \{(J(i,a),t) : t \subseteq \textstyle\bigcup_{b\neq a}\vars(c_{J(i,b)})\},
  \qquad |S_{\mathrm{loc}}|\le \alpha\beta\,2^{(\beta-1)k}.
\]
For fixed $k$ and $\beta$ this column bound is linear in $\alpha$. It is not a
bound on elimination time. The same count at $\beta=\lceil\log_2(m)/k\rceil$ is $O(m^2\log m)$
when $\alpha\propto m$. The 2015 paper argues that the tuples are visible in the
support of $g$, because a small set of clauses is typically determined by its set of
variables. That argument is informal, and collisions can erase leading monomials, so we
do not assume tuple recovery. Compared with the scheme of Levy-dit-Vehel and Perret,
each multiplier is restricted to the variables of its tuple mates. That restriction
makes products cancel, but it also yields the unconditional bound of
\cref{prop:struct}. Separately, the ciphertext support guides a practical
heuristic (\cref{sec:exp-ks}), which need not recover the original
multipliers.

\paragraph{Example.} For the toy key~\eqref{eq:toy}, $\beta=3$ and $m=3$, every
multiplier $t$ of $\nc_j$ can be restricted to the four variables outside
$\vars(c_j)$, so each clause contributes $16$ candidate products. With only three
clauses the generic, tuple-free and local sets coincide and have $48$ columns of rank
$44$ among the $2^7$ monomials. Gaussian elimination reduces the ciphertext $g$ of
\cref{sec:scheme} to $0$ and $g\oplus1$ to the constant $1$, so the public
data alone show $y=0$.

\paragraph{Scope.} The attack recovers the plaintext from a single fresh ciphertext whenever the
public candidate space contains its difference from the plaintext. For fixed
$k$ and $\beta$ this gives polynomial-time recovery for kryptoSAT, hence also a
perfect distinguisher for encryptions of two distinct messages. No decryption
oracle or knowledge of the planted assignment is required.

\paragraph{Fresh ciphertexts.}
All three arXiv versions encrypt by~\eqref{eq:enc}. For fixed $\beta$ and $k$ the
generic and tuple-free matrices both have polynomial size and both yield the
functional of \cref{cor:public}. This holds for every $\alpha$, including
the cyclic choice $\alpha=m$, and for the proof-of-concept variant when $\beta<m$.
The asymptotic statement also covers the larger keys suggested in v2 ($n>2^{23}$)
and v3 ($n>2^{14}$). \cref{sec:scaling} times the local attack up to
$n=2^{16}$: attack and encryption times grow at about the same rate. Changing the planting
distribution does not affect the argument as long as the clauses have a common
satisfying assignment (\cref{sec:keys}). The salt and re-encryption check do not alter the required
representation, and the passive attack needs neither the seed nor a modified
ciphertext. In a multi-key chain each copy of the bit is an exact encryption under
its own key. If a public invertible linear map precedes encryption, recovering all
encoded bits and inverting the map recovers the original message.

\paragraph{Logarithmic tuple length.}
For fixed $k$ and $\beta=\lceil\log_2(m)/k\rceil$, the tuple-free column bound of
\cref{prop:struct} and the row bound $\binom{m}{\beta}2^{\beta k}$ are
both $2^{O(\log^2 m)}$. Enumerating the products and eliminating therefore gives a
quasi-polynomial-time attack. This upper bound does not exclude a polynomial-time
attack. With $\alpha=m$ and known tuples, $S_{\mathrm{loc}}$ has only
$O(m^2\log m)$ columns. We have not proved that the ciphertext support yields a
comparably small sufficient space in this regime. \cref{sec:logbeta} tests the
local heuristic for small keys.

\paragraph{Evaluated ciphertexts.} The attack also decrypts the output of a
homomorphic evaluation (\cref{sec:scheme}), as long as the evaluation is exact.
Such an output is again an exact ciphertext $y\oplus\sum_j h_j\nc_j$, so
\cref{prop:decide} applies. Only the multiplier degree $\max_j\deg h_j$ grows, and
it bounds the generic candidate set of \cref{cor:generic}. Under XOR the multipliers
add, so the bound is the larger of the two input bounds. For AND, write
$g_i=y_i\oplus a_i$ with $a_i=\sum_j h_{ij}\nc_j$. Then
\[
  g_1g_2=y_1y_2\oplus a_1g_2\oplus y_1a_2 .
\]
The term $y_1a_2$ keeps the multipliers of $a_2$, because $y_1$ is a constant. The
term $a_1g_2$ has multipliers $h_{1j}g_2$. For fresh inputs their degree is at most
$(\beta-1)k+\beta k=(2\beta-1)k$. By induction on the gates, after binary
multiplicative depth $r$ the multiplier degree is at most $(2^r\beta-1)k$ and the
ciphertext degree at most $2^r\beta k$. The attacker takes this bound from the
public circuit. It cannot be read off the output, because cancellations can lower
the degree of the output without lowering that of the multipliers. For fixed $r$,
$\beta$ and $k$, the generic set with $d=(2^r\beta-1)k$ therefore has polynomial
size, and any output given in ANF is decrypted in polynomial time, whatever the
size of the circuit. We did not implement these larger matrices.

\paragraph{Truncation during evaluation.}
Version v3 proposes discarding monomials of degree greater than $L$ after
homomorphic multiplication. If $g$ is the exact product and $T$ the discarded
tail, the resulting polynomial $g'=g\oplus T$ satisfies
$g'(\priv)=g(\priv)\oplus T(\priv)$. The tail need not belong to the public ideal. Even ideal membership alone would
not place $T$ in the chosen bounded span. For a standalone truncated output the
span test may fail, and any bit it returns equals $g'(\priv)$, not necessarily the
intended result. This leaves recovery of the intended result unresolved in general.
It does not restore confidentiality of fresh encryptions, which remain exact.
Truncation is thus a potential source of error, not a security argument.

\paragraph{Security bound.} For fixed $k$ and $\beta$, every fresh kryptoSAT
ciphertext is decrypted with $O(NR\min(N,R))$ bit operations, where
$N\le m^\beta 2^{(\beta-1)k}/(\beta-1)!$ and $R\le\binom m\beta 2^{\beta k}$
(\cref{prop:struct}), so kryptoSAT is not more secure than this
bound, polynomial of degree about $3\beta$ in $m$. At concrete parameters the bound
is weak. At the 2015 benchmark ($n=1024$, $m=5n$, $k=3$) it amounts to about
$2^{85}$ operations for $\beta=2$ and $2^{127}$ for $\beta=3$, compared with $2^{130}$
and $2^{197}$ for the generic set. The practical break at these parameters
(\cref{sec:exp-ks}) rests on a heuristic choice of $S$ whose every answer is
certified by \cref{prop:decide}, but whose success is an empirical, not a
proved, statement.

\subsection{Attack on the scheme of Levy-dit-Vehel and Perret}\label{sec:lp}

The attack is not specific to $\B$ or to the tuple structure of kryptoSAT. We apply it
to the scheme described in the 2003 research report~\cite{LevyPerret2003}. The proof
does not depend on how the clauses are sampled, but comparison with the report's
experiments requires reconstructing parts of the generator.

\paragraph{Attack.} This is \cref{prop:decide} with $K=\mathbb{F}_q$,
$f_j=p_j$ and $z=y$: every product $t\,p_j$ vanishes at $y$, the plaintext $M$ is the
unique constant with $c-M\in V_S$, and reducing $c$ by an echelon basis of $V_S$ in
graded order leaves exactly $M$ once $S$ contains the products used by the sender.
The multipliers have degree at most $2$, so \cref{cor:generic} gives a
polynomial-time decryption with the public set of all products $t\,p_j$,
$\deg t\le 2$. At the report's parameters ($n=500$, $m=1750$) this set has about
$2\cdot 10^8$ columns, large but polynomial. A much smaller set suggested by the
ciphertext support suffices in practice (\cref{sec:exp-lp}).

\paragraph{Example.} For the ciphertext $c$ of \cref{sec:lp-scheme} the
generic set has $3\binom{9}{2}=108$ columns. Each clause polynomial is monic with
leading monomial the product of its variables, so a monomial $\mu$ of $c$ divisible by
$x_1x_2x_3$ proposes the column $(1,\mu/x_1x_2x_3)$, and similarly for the other
clauses. The terms $x_1x_2x_3x_4x_6$, $3x_1x_2x_3$ and $2x_1x_2x_5x_6x_7$ propose
$x_4x_6\,p_1$, $p_1$ and $x_2x_5\,p_3$, no other term proposes anything, and reducing
$c$ by these three columns leaves the constant $2=M$.

\paragraph{Security bound.} With $N\le m\binom{n+2}{2}$ columns and
$R\le\binom{n+5}{5}$ rows, the generic attack costs $O(NR\min(N,R))$ operations in
$\mathbb{F}_q$ for every ciphertext, about $2^{93}$ at the report's parameters
($n=500$, $m=1750$). As for kryptoSAT, the practical attack is much faster but
heuristic.

\subsection{Attack on equilibrium SAT}\label{sec:cho-attack}

\paragraph{The equilibrium predicate is linear.} For clause $c_j$ let
\[
  \ell_j(x)=\sum_{\text{positive } x_v\in c_j}x_v+\sum_{\text{negative }\neg x_v\in
  c_j}(1-x_v)
\]
be its number of true literals. An equilibrium clause is the affine
equation $\ell_j(x)=k$ over $\mathbb{Q}$. Write $\Lambda\in\mathbb{Z}^{(mn/k)\times n}$ for the
signed incidence matrix, $\Lambda_{jv}=+1$ if $x_v\in c_j$ and $\Lambda_{jv}=-1$ if
$\neg x_v\in c_j$, and $\nu_j$ for the number of negative literals of $c_j$. The public
key is then the linear system $\Lambda z=r$ with $r_j=k-\nu_j$.

\subsubsection{Rank-independent plaintext recovery}\label{sec:cho-plain}

We view the scheme as a Polly Cracker over $\mathbb{Q}$. Let $t_j=k$ at even width and let $t_j\in\{k,k+1\}$ be the count specified by the
clause group in Method~4. The public generators $f_j(z)=\ell_j(z)-t_j$ vanish at $x$.
Identify the transmitted spectrum with the affine polynomial
\[
  P_{a,\bar a}(z)=\sum_v\bigl(a_vz_v+\bar a_v(1-z_v)\bigr),\qquad P_{a,\bar a}(x)=\mu_x(a,\bar a).
\]

\begin{proposition}[rank-independent plaintext recovery]\label{prop:cho-plain}
  Let the counts be transmitted exactly. For every honestly generated ciphertext of
  Methods~2, 3 and~4, linear algebra over
  $\mathbb{Q}$ recovers the plaintext in deterministic polynomial time, independently
  of the rank of $\Lambda$. The same holds for the corresponding encodings of~\cite{Cho2026}.
  For partitioned encryption we assume that the clause groups are public.
\end{proposition}
\begin{proof}
  Write $E$ for the selected clauses and $F=\sum_{j\in E}f_j$. In Method~4,
  $P_{a,\bar a}=F+kp+(k+1)(e-p)$, whence
  \[
    (k+1)e-P_{a,\bar a}=p-F.
  \]
  This is an exact ciphertext of $p$ with constant multipliers. Equivalently, any
  rational solution of the public equations gives the correct measure, whether or
  not it is Boolean.

  In Methods~2 and~3 put $Q=P_{a,\bar a}-ke$. Before the swap the corresponding
  polynomial is $F$. If $v$ is the swapped coordinate and $\delta$ the negative
  literal count minus the positive one there before the swap, then
  \[
    Q=F+\delta(2z_v-1).
  \]
  In Method~2 the bit is $1$ precisely when $Q$ belongs to the rational span of the
  $f_j$: for $\delta=0$ we have $Q=F$, whereas for $\delta\ne0$ we have $Q(x)\ne0$.

  In Method~3, $|\delta|=p$. Adjoin the public equations $g_i=z_i^2-z_i$, which
  also vanish at $x$. Squaring eliminates the unknown sign at a Boolean point:
  \[
    Q^2-p^2=F\bigl(F+2\delta(2z_v-1)\bigr)+4\delta^2 g_v.
  \]
  Thus $Q^2-p^2$ lies in the public span of $f_j$, $z_i f_j$ and $g_i$ for all
  $i,j$. Neither $E$ nor $v$ nor $\delta$ is needed to form this span.
  By \cref{prop:decide}, the constant modulo the indicated span is
  unique in each exact representation. For Method~3 it is $p^2$, whose nonnegative
  integer square root gives $p$.

  All these spaces have spanning sets of polynomial size in the monomial basis of
  degree at most two. The coefficients have polynomial bit length, so exact rational
  elimination and integer square root take polynomial time. The identities depend
  only on the clause counts and the encoding, not on the distribution of $E$ or the
  construction of the clauses.
\end{proof}

The proof uses only that the receiver's reference measure is a public function of
the encoding. The same argument therefore covers any swap encoding on odd-width
clauses with public group labels, for instance Method~3 applied to clauses drawn
from the published groups in known numbers: with $M_0=\sum_{j\in E}t_j$ determined by
these numbers, $Q=P_{a,\bar a}-M_0=F+\delta(2z_v-1)$ as before. Without the labels the
receiver cannot compute $M_0$ either (\cref{sec:cho-claims}).

\subsubsection{Rank-conditional key recovery}\label{sec:cho-key}

\begin{proposition}[rank-conditional key recovery]\label{prop:cho}
  For the $2k$-literal public key, both $x$ and its complement $\mathbf 1-x$ solve
  $\Lambda z=r$, and $\mathbf 1-2x\in\ker\Lambda$. If $\operatorname{rank}\Lambda=n-1$, the solutions
  of $\Lambda z=r$ in $\B^n$ are exactly $x$ and $\mathbf 1-x$, and both decrypt every
  ciphertext of Methods~2 and~3. For the published groups of Method~4, $r_j=t_j-\nu_j$
  with the public number $t_j\in\{k,k+1\}$ of true literals, and if
  $\operatorname{rank}\Lambda=n$, then $x$ is the only solution.
\end{proposition}
\begin{proof}
  $\ell_j(\mathbf 1-x)=2k-\ell_j(x)=k$, so $\mathbf 1-x$ is a solution, and the
  difference of two solutions lies in $\ker\Lambda$. If the rank is $n-1$, the rational
  solutions form the line $x+\lambda(\mathbf 1-2x)$. Its coordinate
  $x_v+\lambda(1-2x_v)$ lies in $\{0,1\}$ only for $\lambda\in\{0,1\}$. A swap does not
  change $\sum_v(a_v+\bar a_v)=2ke$, so $\mu_{\mathbf 1-x}=2ke-\mu_x$ and
  $|\mu_{\mathbf 1-x}-ke|=|\mu_x-ke|$, which is what Methods~2 and~3 decrypt. In
  Method~4 every right-hand side is public, and full rank leaves one solution.
\end{proof}

Under these rank conditions Gaussian elimination recovers a working private key. The
equations also hold modulo $2$, where they read
$\sum_{v\in\vars(c_j)}z_v=t_j+\nu_j$, and the same argument works over $\B$ whenever the
rank over $\B$ is $n-1$ (resp.\ $n$), the all-ones vector taking the place of
$\mathbf 1-2x$. In the experiments we checked the resulting Boolean solutions against
the integer equations. Every sampled key had rank $n-1$ over $\B$ at even width or
$n$ for the split clauses of Method~4. The number of equations alone does not imply
these ranks. For example, two balanced instances on disjoint variable sets admit
independent complementation, so the combined matrix has nullity at least two even
when each component has many more equations than variables.

With these public counts, \cref{prop:cho} also applies under its respective
rank hypotheses.
Before the extension, a clause $D(l,i)\vee\neg D(l+1,i')$ with exactly one true literal
says that $D(l,i)$ and $D(l+1,i')$ take the same value under $x$. The lattice is
connected, so these $2n$ equations alone fix $x$ up to the complement. After the
extension they are no longer individually public, and we do not prove a rank bound.

\paragraph{Example.} For the seven clauses of \cref{sec:cho} the public system
$\Lambda z=r$ reads $z_1+z_2+z_3+z_6=2$, $z_1+z_2-z_5+z_7=1$, and so on. Its matrix has
rank $6=n-1$ over $\mathbb{Q}$ and over $\B$, so by \cref{prop:cho} the
Boolean solutions are exactly $x$ and $\mathbf 1-x$, and either decrypts. Without
solving for a key, the attacker forms $Q=P_{a,\bar a}-ke$ for a received spectrum. For
the bit $1$ (swap of $x_2$) one finds $Q=f_1+f_2+f_3$ in the rational span of the
$f_j$. For the bit $0$ (swap of $x_7$, $\delta=-1$) one finds $Q=f_1+f_2+f_3+1-2z_7$,
which is not in that span, as \cref{lem:one} confirms: $Q(x)=1\ne0$. Deciding
membership needs only the public $f_j$, not the selected clauses.

\paragraph{Security bound.} At the proposed parameters ($m=20$, $k=2$, $n=1024$) the
linear span has $mn/k=10\,240$ columns for Method~2 and $2mn/(2k+1)=8192$ for
Method~4, over $n+1$ monomials, so
plaintext recovery costs about $2^{33}$ rational operations. The quadratic span for
Method~3 has about $2^{23}$ columns over $2^{19}$ monomials, about $2^{61}$ operations
by the crude bound of \cref{cor:generic}. Key recovery under the rank
conditions is Gaussian elimination over $\B$ on a $10\,240\times1024$ matrix, about
$2^{33}$ bit operations.

\subsubsection{Interpretation of the security claims}\label{sec:cho-claims}

The three new ideas listed in \cref{sec:cho} do not protect the encodings:
\begin{enumerate}[leftmargin=*]
\item \emph{A public exact count gives an affine equation.} A clause predicate that
  accepts exactly the assignments with a number of true literals in a set $W$ is the
  zero set of $\prod_{w\in W}(\ell_j-w)$, a polynomial of degree $|W|$ over
  $\mathbb{Q}$. The disjunction has $W=\{1,\ldots,k\}$ and the degree-$k$ generator of
  \cref{sec:attack} up to a scalar on Boolean inputs. The equilibrium clause
  has $|W|=1$. It is the known count, not marginal balance, that makes the constraint
  affine. The split published in Method~4, and in a
  variant with $k-1$ and $k+1$ true literals claimed in~\cite{ChoPatent2025}, again
  gives every clause a single admissible count. Without the split, odd clauses would
  give the quadratic generators $(\ell_j-k)(\ell_j-k-1)$. The receiver can still
  evaluate $\mu_x$, but the sender lacks the labels needed to choose the prescribed
  numbers from the two groups. Nor does $e$ alone fix the reference measure for a
  swap: it is $ke$ plus the number of selected clauses with $k+1$ true literals.
\item \emph{Counting does not hide the span.} Membership in a rational span does not
  imply representability by a nonnegative integer combination of incidence vectors,
  much less by a subset of size $e$. \cref{prop:cho-plain} recovers the
  message under the promise of honest encryption. It neither decides arbitrary
  spectrum realizability nor recovers the selected subset.
\item \emph{The perturbation is the message, not noise.} The swap preserves an exact
  relation: after squaring, even the unknown sign disappears modulo the Boolean
  equations. No approximation to the measure is needed.
\end{enumerate}
Cho argues that finding the private key ``requires search algorithms rather than
mathematical analysis'', so that the scheme is ``immune to various algebraic attacks''.
Worst-case hardness for predicates such as $1$-in-$3$ SAT does not, however,
establish hardness for these planted instances. Even among exact counts the width matters: exactly one
true literal out of two is a parity constraint.

The hardness evidence of~\cite{Cho2026} concerns other attack models and does not
cover this attack. Its solution
counts and solver running times concern $3$-literal clauses with one \emph{or} two true
literals, and its security estimate counts all $20$ states of a $5$-literal clause with
two or three true literals. Neither count distinguishes the two public groups.
Supplementary Note~4 studies resolution width and polynomial calculus degree for an
unsatisfiable perturbation under additional locality assumptions. Its parameter $L$
is the length of a shortest non-contractible repair cycle. Refuting this perturbation
is distinct from recovering a message for a satisfiable planted instance.
Even taking $L$ of order $\sqrt n$ on a square torus, the quantitative implication
for general resolution is limited. By the size--width relation of Ben-Sasson and
Wigderson~\cite{BenSassonWigderson2001}, resolution size is at least
$\exp(\Omega((W-w)^2/n))$ for refutation width $W$ and clause width $w$, so
a width lower bound of order $\sqrt n$ alone yields no superpolynomial size bound
through this inequality. The corresponding tree-like bound is
$2^{\Omega(\sqrt n)}$. For fixed $b>1$ and $L=\Theta(\sqrt n)$ the candidate space
$b^{\Theta(L)}$ of Theorem~2 is likewise $2^{\Theta(\sqrt n)}$. Expansion is a
standard means of proving linear width bounds, but the square torus is not an
expander.

More fundamentally, the unlabelled constraint $(\ell_j-1)(\ell_j-2)=0$ is
quadratic, whereas a public count gives an affine equation, hence a parity
constraint modulo $2$. A monomial count for nonlinear elimination does not apply
to the latter system. Nor do resolution lower bounds transfer to linear algebra:
Tseitin contradictions on suitable bounded-degree expanders require exponentially
long resolution refutations (Urquhart, building on Tseitin, see
Corollary~4.5 of~\cite{BenSassonWigderson2001}), yet Gaussian elimination
over $\B$ detects their inconsistency.

Theorem~3 of Supplementary Note~5 in~\cite{Cho2026} constructs a key-recovery
procedure from a distinguisher, subject to assumptions on ciphertext-distribution
correspondence, pairwise distinguishability and calibration of the distinguisher's
polarity. This direction of reduction does not infer easy distinguishing from easy
key recovery. Instead, \cref{prop:cho-plain} directly distinguishes
honest encryptions of distinct messages by recovering the message, even without a
key. An appended hash tag does not prevent this calculation on the spectrum.
Supplementary Note~6 does not claim a complete reduction for standard IND-CCA.

\subsection{Beyond the three schemes}\label{sec:scope}

\cref{cor:generic} applies over any field when the public generators have
a common zero and the ciphertext has the promised representation. For fixed
generator and multiplier degrees and explicit inputs the field-operation count
is polynomial in $n$ and $m$. \cref{sec:lp} applies it to the scheme of
Levy-dit-Vehel and Perret. The counting constructions of Cho~\cite{Cho2025}
need a separate argument (\cref{sec:cho-attack}). The argument requires a
representation of the message, or a decodable function of it, modulo the public
span. A connection to SAT alone does not supply such a representation. The proposals
of~\cite{Huang2024,Kwala2025} are key exchanges over semirings, which we have not examined. The exact representation guarantee likewise does not extend in general to
noisy Polly Cracker ciphertexts~\cite{Albrecht2011}.

\section{Practical attacks and measurements}\label{sec:experiments}

The proved bounds of \cref{sec:attack} use large public candidate sets. In
practice the ciphertext itself suggests a much smaller set $S$. Because any constant
remainder is certified by \cref{prop:decide}, such a heuristic can fail
but never returns a wrong plaintext. This section describes the heuristics, the
measured running times and their scaling, and the key sizes that a $128$-bit
security level would require.

We implemented reference models of the three schemes and the attacks in Python without
external dependencies (about 350 lines for the kryptoSAT attack), plus tests and an
experiment script, in the directory \texttt{attack/} of~\cite{code}. For the scaling
experiments on kryptoSAT we also ported the model and the attack to C++20
(\texttt{attack/cpp/}). On identical instances it uses the same number of columns as
the Python version. All runs are single-threaded, so that attack and encryption remain
comparable, on a laptop (AMD Ryzen~7 PRO 7840U, 57\,GB, Python~3.14) that was
otherwise idle unless stated. \cref{sec:scaling} shows how much the times change
under load. The measured times serve two purposes. They confirm the predicted scaling
with the parameters, and they give the reader an idea of real running times on
consumer hardware. They are not precise benchmarks, since the absolute values depend
on the machine, its load and the implementation.

\subsection{kryptoSAT}\label{sec:exp-ks}

\paragraph{Information in the ciphertext.} A surviving leading monomial can suggest
several candidate products, only some of which may have occurred. Conversely,
cancellation may remove every occurrence of a variable or even an entire summand.
The relevant empirical question is whether the surviving terms suggest a small
space containing $c-M$.

\paragraph{Heuristic candidate selection.} The implementation uses the support of $g$ to select a
ciphertext-dependent set $S$ as follows. \begin{enumerate}[leftmargin=*]
\item \emph{Direct multipliers.} For $t$ disjoint from $\vars(c_j)$ the leading
  monomial of $t\,\nc_j$ is
  $\vars(c_j)\cup t$. So every monomial $M$ of $g$ with $\vars(c_j)\subseteq M$ proposes
  $(j, M\setminus\vars(c_j))$.
\item \emph{Tuple windows.} The union of $\vars(c_j)$ and the direct multipliers of $c_j$
  is its \emph{neighbourhood}. Clauses lying entirely inside it are its likely tuple
  mates, and for every set of $\beta-1$ of them we add all monomials over their variables
  as multipliers of $\nc_j$.
\item\label{step:repair} \emph{Repair.} Collisions can cancel all leading monomials that reveal a mate
  (this happens mainly for $\beta=2$ and for mates sharing a variable with $c_j$). We
  therefore reduce $g$ and let every leftover monomial $M$ propose all $(j,t)$ with
  $t\subseteq M\setminus\vars(c_j)$ for each clause $c_j$ whose negated literals lie in $M$.
  If this stalls, we widen the neighbourhood to all monomials of $g$ sharing at least two
  variables with $c_j$, and repeat.
\end{enumerate}
The selection of $S$ is heuristic. By \cref{prop:decide}, a constant
remainder certifies the bit, as it did in our experiments. It certifies only
$g\oplus y\in V_S$, not $S^*\subseteq S$: different products may represent the
same polynomial. Thus success does not establish recovery of the original windows
or multiplier supports. Unlike $S_{\mathrm{str}}$, the local heuristic gives no
guarantee. We store the matrix sparsely and eliminate in graded monomial order. In practice
most columns had distinct leading monomials and fill-in remained small.

\paragraph{Results.} \cref{tab:results} reports the attack on our model of the
scheme and on the 2015 proof of concept. ``Broken'' counts ciphertexts whose bit was recovered from the public
key and the ciphertext alone. Each model trial uses a fresh key for one bit. The C++
proof of concept (PoC) uses one key per size for all bits in the row. Thus the model
rows cover $86$ keys and $86$ ciphertexts, the PoC rows $3$ keys and $20$ ciphertexts.
The local heuristic recovered every bit in these trials. Unlike the full candidate
space, however, the heuristic offers no guarantee of recovery.

\begin{table}[ht]
  \centering
  \caption{Attack results with $k=3$ and $m=5n$. Entries other than the success count
    are means over the trials in the ``broken'' column. ``Columns'' is the mean of
    $|S|$. Times are per ciphertext bit.}
  \label{tab:results}
  \begin{tabular}{lrrrrrrr}
    \toprule
    source & $n$ & $\beta$ & broken & terms & columns & enc.\ [s] & att.\ [s]\\
    \midrule
    model & 64 & 2 & 10/10 & 5\,074 & 34\,851 & 0.00 & 0.2\\
    model & 128 & 2 & 10/10 & 11\,057 & 26\,693 & 0.01 & 0.3\\
    model & 256 & 2 & 10/10 & 23\,378 & 33\,589 & 0.02 & 0.4\\
    model & 512 & 2 & 10/10 & 47\,595 & 51\,973 & 0.03 & 0.9\\
    model & 1024 & 2 & 3/3 & 95\,622 & 90\,205 & 0.08 & 2.2\\
    \midrule
    model & 64 & 3 & 10/10 & 43\,433 & 212\,048 & 0.03 & 0.7\\
    model & 128 & 3 & 10/10 & 102\,240 & 1\,590\,230 & 0.07 & 5.7\\
    model & 256 & 3 & 10/10 & 219\,834 & 856\,757 & 0.16 & 3.9\\
    model & 512 & 3 & 10/10 & 453\,636 & 806\,716 & 0.36 & 6.1\\
    model & 1024 & 3 & 3/3 & 926\,557 & 1\,630\,846 & 0.87 & 16.1\\
    \midrule
    PoC (C++) & 128 & 3 & 8/8 & 151\,528 & 673\,121 & 0.51 & 2.7\\
    PoC (C++) & 256 & 3 & 8/8 & 335\,776 & 1\,038\,541 & 1.17 & 5.4\\
    PoC (C++) & 1024 & 3 & 4/4 & 1\,406\,146 & 3\,935\,460 & 5.06 & 31.6\\
    \bottomrule
  \end{tabular}
\end{table}

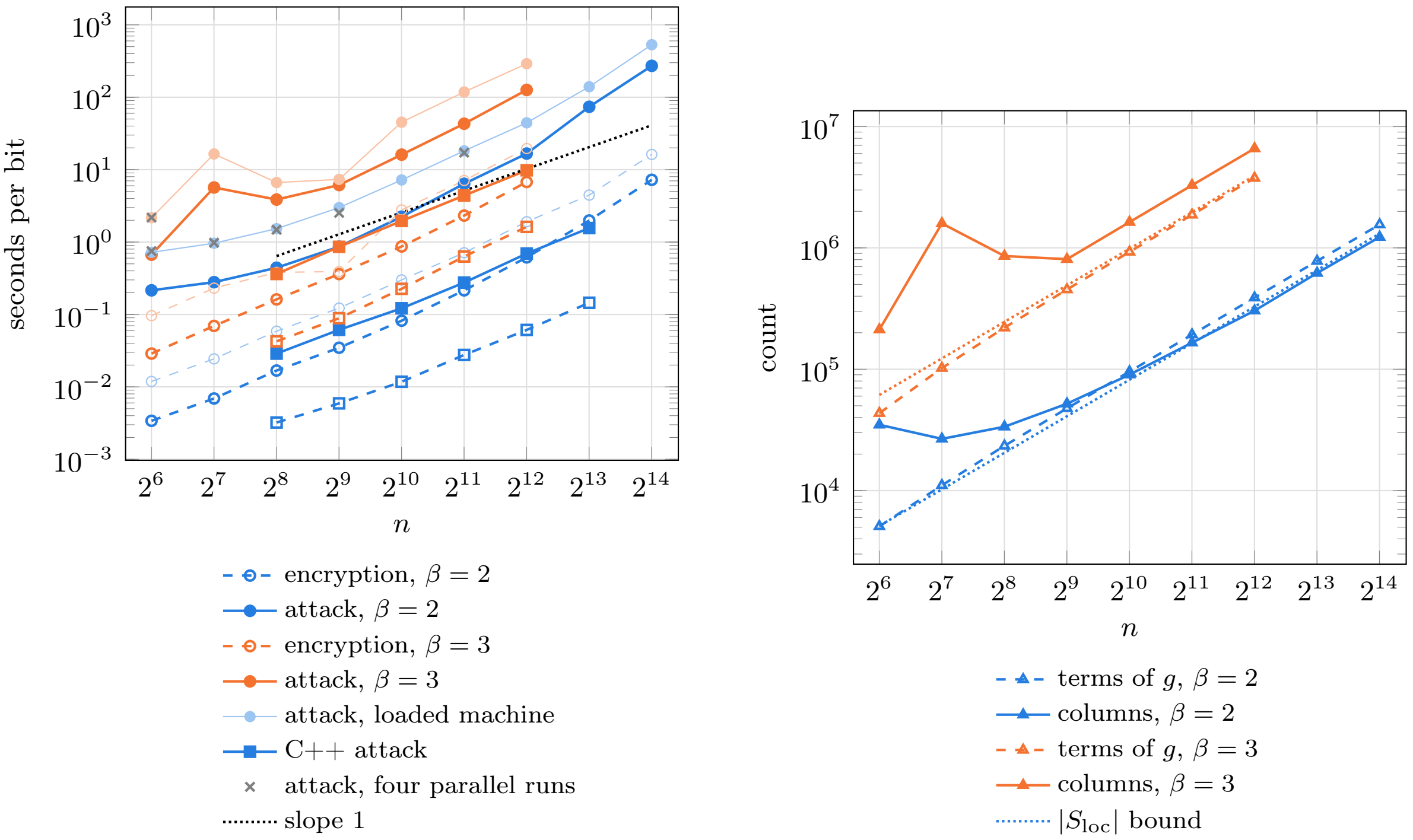
\begin{figure}[t]
  \centering
  \begin{tikzpicture}
    \begin{loglogaxis}[scaling, ylabel={seconds per bit},
        xmin=48, xmax=22000]
      \addplot[seriesA, enc] table[x=n, y=enc] {run2-beta2.dat};
      \addlegendentry{encryption, $\beta=2$}
      \addplot[seriesA, att] table[x=n, y=att] {run2-beta2.dat};
      \addlegendentry{attack, $\beta=2$}
      \addplot[seriesB, enc] table[x=n, y=enc] {run2-beta3.dat};
      \addlegendentry{encryption, $\beta=3$}
      \addplot[seriesB, att] table[x=n, y=att] {run2-beta3.dat};
      \addlegendentry{attack, $\beta=3$}
      \addplot[seriesA!45, att, thin] table[x=n, y=att] {run1-beta2.dat};
      \addlegendentry{attack, loaded machine}
      \addplot[seriesA!45, enc, thin, forget plot] table[x=n, y=enc] {run1-beta2.dat};
      \addplot[seriesB!45, att, thin, forget plot] table[x=n, y=att] {run1-beta3.dat};
      \addplot[seriesB!45, enc, thin, forget plot] table[x=n, y=enc] {run1-beta3.dat};
      \addplot[seriesA, att, mark=square*] table[x=n, y=att] {cpp-run-c-beta2.dat};
      \addlegendentry{C++ attack}
      \addplot[seriesA, enc, mark=square, forget plot] table[x=n, y=enc] {cpp-run-c-beta2.dat};
      \addplot[seriesB, att, mark=square*, forget plot] table[x=n, y=att] {cpp-run-c-beta3.dat};
      \addplot[seriesB, enc, mark=square, forget plot] table[x=n, y=enc] {cpp-run-c-beta3.dat};
      \addplot[only marks, mark=x, gray] table[x=n, y=att] {run0-beta2.dat};
      \addlegendentry{attack, four parallel runs}
      \addplot[only marks, mark=x, gray, forget plot] table[x=n, y=att] {run0-beta3.dat};
      \addplot[black, densely dotted, domain=256:16384, samples=2] {x/400};
      \addlegendentry{slope 1}
    \end{loglogaxis}
  \end{tikzpicture}\hfill
  \begin{tikzpicture}
    \begin{loglogaxis}[scaling, ylabel={count},
        xmin=48, xmax=22000]
      \addplot[seriesA, enc, mark=triangle] table[x=n, y=terms] {run2-beta2.dat};
      \addlegendentry{terms of $g$, $\beta=2$}
      \addplot[seriesA, att, mark=triangle*] table[x=n, y=columns] {run2-beta2.dat};
      \addlegendentry{columns, $\beta=2$}
      \addplot[seriesB, enc, mark=triangle] table[x=n, y=terms] {run2-beta3.dat};
      \addlegendentry{terms of $g$, $\beta=3$}
      \addplot[seriesB, att, mark=triangle*] table[x=n, y=columns] {run2-beta3.dat};
      \addlegendentry{columns, $\beta=3$}
      \addplot[seriesA, densely dotted, domain=64:16384, samples=2] {80*x};
      \addlegendentry{$|S_{\mathrm{loc}}|$ bound}
      \addplot[seriesB, densely dotted, domain=64:4096, samples=2, forget plot] {960*x};
    \end{loglogaxis}
  \end{tikzpicture}
  \caption{Scaling of the local attack with the key size at fixed tuple length ($k=3$,
    $m=\alpha=5n$). Left: mean encryption (dashed, open marks) and attack (solid, filled
    marks) time per bit. Bold lines: Python, single run on an otherwise idle machine;
    squares: C++ reference run at fixed clock (encryption open, attack filled); light
    lines: Python, two concurrent runs at reduced clock rate; crosses: four concurrent
    runs. Right: mean
    number of ciphertext terms and of matrix columns $|S|$, with the bound
    $\alpha\beta 2^{(\beta-1)k}$ on $|S_{\mathrm{loc}}|$ (dotted).}
  \label{fig:scaling}
\end{figure}

\begin{figure}[t]
  \centering
  \begin{tikzpicture}
    \begin{loglogaxis}[scaling, ylabel={seconds per bit},
        xmin=56, xmax=600, ymin=0.01, ymax=1000]
      \addplot[seriesA, enc] table[x=n, y=enc] {run2-beta-log.dat};
      \addlegendentry{encryption}
      \addplot[seriesA, att] table[x=n, y=att] {run2-beta-log.dat};
      \addlegendentry{attack}
      \addplot[seriesA!45, att, thin] table[x=n, y=att] {run1-beta-log.dat};
      \addlegendentry{attack, loaded machine}
      \addplot[seriesA!45, enc, thin, forget plot] table[x=n, y=enc] {run1-beta-log.dat};
      \addplot[seriesA, att, mark=square*] table[x=n, y=att] {cpp-run-c-beta-log.dat};
      \addlegendentry{C++ attack}
      \addplot[seriesA, enc, mark=square, forget plot] table[x=n, y=enc] {cpp-run-c-beta-log.dat};
      \addplot[seriesB, att, mark=none, densely dashed] table[x=n, y=att] {run2-beta3.dat};
      \addlegendentry{attack, fixed $\beta=3$}
      \addplot[gray, thin, mark=none, forget plot] coordinates {(102.4,1e-6) (102.4,1e12)};
    \end{loglogaxis}
  \end{tikzpicture}\hfill
  \begin{tikzpicture}
    \begin{loglogaxis}[scaling, ylabel={count}, xmin=56, xmax=600, ymin=1e3, ymax=1e9]
      \addplot[seriesA, enc, mark=triangle] table[x=n, y=terms] {run2-beta-log.dat};
      \addlegendentry{terms of $g$}
      \addplot[seriesA, att, mark=triangle*] table[x=n, y=columns] {run2-beta-log.dat};
      \addlegendentry{columns}
      \addplot[seriesA, densely dotted, const plot, mark=none]
        table[x=n, y expr={5*\thisrow{n}*\thisrow{beta}*2^(3*(\thisrow{beta}-1))}]
        {run2-beta-log.dat};
      \addlegendentry{$|S_{\mathrm{loc}}|$ bound}
      \addplot[gray, thin, mark=none, forget plot] coordinates {(102.4,1e-6) (102.4,1e12)};
    \end{loglogaxis}
  \end{tikzpicture}
  \caption{Logarithmic tuple length $\beta=\lceil\log_2(m)/k\rceil$ with $k=3$ and
    $m=\alpha=5n$: $\beta=3$ left of the vertical line ($m\le512$), $\beta=4$ right of
    it. Left: mean encryption and attack time per bit, Python single run (bold), two
    concurrent Python runs at reduced clock rate (light) and the C++ reference run
    (squares), with the Python attack at fixed $\beta=3$ for comparison. Right: mean ciphertext terms, matrix columns and the bound
    $\alpha\beta2^{(\beta-1)k}$ on $|S_{\mathrm{loc}}|$ at the sampled $n$.}
  \label{fig:logbeta}
\end{figure}
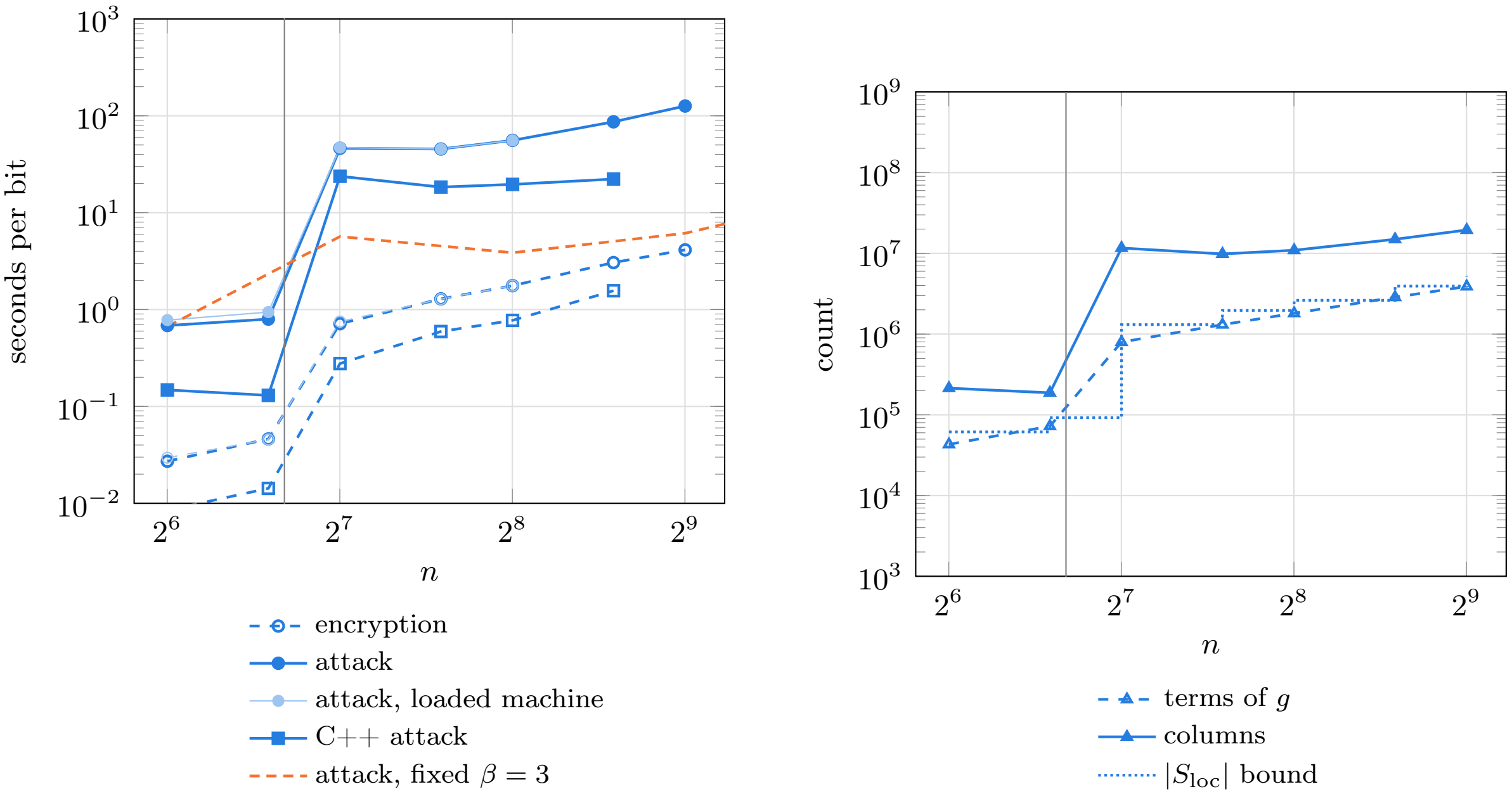

The heuristic need not identify the exact tuples: for the model rows the ratio of the
mean column count to the bound $\alpha\beta 2^{(\beta-1)k}$ on $|S_{\mathrm{loc}}|$ lies
between $1.1$ and $13$, with the largest ratios at small $n$, where the wider
neighbourhood of \cref{step:repair} is needed more often. At the benchmark parameters ($n=1024$,
$\beta=3$) the mean attack time is 16.1 seconds per bit for the model and 31.6
seconds per bit for the proof-of-concept output, about $19$ times the encryption time
of the same Python implementation. For the PoC rows the encryption time is that of the
C++ binary per bit, including process start-up. The C++ port of the attack decrypts
model ciphertexts at the benchmark parameters in $2.0$ seconds per bit, about $9$
times its own encryption time (\cref{sec:scaling}).

\paragraph{The 2015 implementation.} We also attacked ciphertexts produced by the
original C++ proof of concept~\cite{code} (rows ``PoC'' in \cref{tab:results}),
parsing its DIMACS public keys and ANF ciphertext files. This implementation deviates
from the kryptoSAT paper. With the indexing of~\eqref{eq:enc}, \texttt{src/encrypt.h}
multiplies every $R_{i,a}$ of tuple $i$ by the negated clause $\nc_{\sigma(i+\beta)}$
of the clause just after the window, instead of by $\nc_{\sigma(i+a-1)}$, while
$R_{i,a}$ still depends on the variables of the other positions in the window. Every
negated public clause vanishes at $\priv$, so decryption is unaffected. The multipliers
still have degree at most $(\beta-1)k$, so \cref{cor:generic} applies
unchanged. For $\beta<m$ they live on the variables of $\beta-1$ clauses other than
the factor, so \cref{prop:struct} applies as well. The PoC uses $\beta=3$
and $m=5n$. The local attack succeeded on these ciphertexts as well.

\subsubsection{Scaling with the key size}\label{sec:scaling}

For fixed $k$ and $\beta$ the ciphertext has at most $1+\alpha 2^{\beta k}$ terms and
encryption takes $O(\alpha\beta 2^{\beta k})$ operations, both linear in $n$ for
$\alpha=m=5n$. The bound on $|S_{\mathrm{loc}}|$ is linear as well. If the local
heuristic keeps the column count within a constant factor of this bound and the
elimination has bounded fill-in, its cost is also linear in $n$, so attack and
encryption should follow the same power law $n^1$. \cref{fig:scaling} tests this
up to $n=\maxNTwoB$ for $\beta=2$ and $n=\maxNThreeB$ for $\beta=3$, three trials per
$n$ above $1024$. Every bit was recovered. Least-squares fits of $\log t$ against
$\log n$ for $n\ge256$ give exponents of $\slopeTermsTwoB$ and $\slopeTermsThreeB$ for
the ciphertext length, $\slopeColsTwoB$ and $\slopeColsThreeB$ for the column count,
$\slopeEncTwoB$ and $\slopeEncThreeB$ for the encryption time, and $\slopeAttTwoB$ and
$\slopeAttThreeB$ for the attack time ($\beta=2$ and $\beta=3$, respectively). The operation counts thus grow linearly, as predicted. The column count grows
slightly more slowly, because small keys need the wider neighbourhood more often. The
running times grow faster because the cost per operation rises with $n$: monomials
are $n$-bit integers, and the working set reaches several gigabytes. Encryption is
subject to the same effect, so for $n\ge256$ the attack takes $25$ to $38$ times the
encryption time at $\beta=2$ and $17$ to $24$ times at $\beta=3$.

The C++ port (square marks in \cref{fig:scaling}) interns monomials as integer
identifiers and stores the columns in block arenas. In a reference run at a fixed
clock of $4.8$ to $5.0$\,GHz, with three repetitions of three trials per $n$, the
operation counts again grow linearly (columns $n^{\slopeColsTwoC}$ and
$n^{\slopeColsThreeC}$ for $\beta=2$ and $3$), and the attack time grows like
$n^{\slopeAttTwoC}$ and $n^{\slopeAttThreeC}$. The remaining excess over $n^1$ is the
cost of hash-table lookups, which rises as the tables outgrow the caches: at
$\beta=3$ the attack spends about $0.9\,\mu$s per column at $n=256$ and $1.5\,\mu$s
at $n=4096$. The $n$-bit integers therefore explain the steeper Python exponents
only in part. Over $n\ge256$ the C++ attack takes $6$ to $11$ times the C++ encryption time.
At $n=2^{10}$ and $\beta=3$ it needs $2.0$ seconds and $0.2$\,GB per bit, at $n=2^{12}$
$9.8$ seconds and $0.8$\,GB. Two further C++ runs on a throttled processor, usable
only for ratios and memory, reached $\beta=3$ at $n=2^{15}$ ($5.3\cdot10^7$ columns,
$6.0$\,GB) and $\beta=2$ at $n=2^{16}$ ($0.8$\,GB), with the attack taking about $6$
and $7$ times the encryption time. Every ciphertext of all three runs was
decrypted.

The absolute times depend on the load of the machine. In a first run with two
concurrent processes the processor ran at about $1.4$\,GHz instead of up to $5$\,GHz,
and the times were two to three times longer (light lines in
\cref{fig:scaling}). Crosses show the means of an aborted run with four
concurrent processes. The exponents fitted to the first run differ from those above
by up to $0.21$ in either direction (attack $\slopeAttTwoA$ and $\slopeAttThreeA$,
encryption $\slopeEncTwoA$ and $\slopeEncThreeA$), so only their first decimal is
meaningful. The largest instances were limited by memory, which also grows linearly:
$\beta=2$ reached $n=2^{14}$, the key size v3 calls ``more advisable'', at about
$270$ seconds per bit, whereas $\beta=3$ at $n=2^{13}$ exhausted the $57$\,GB
available to our pure Python implementation, which stores every column as a set of
monomials, whereas the C++ port needs $1.5$\,GB there. Extrapolation beyond the measured range is no measurement, but nothing in
the data suggests that larger keys change the ratio of attack to encryption cost.

\subsubsection{Logarithmic tuple length}\label{sec:logbeta}

With $\beta=\lceil\log_2(m)/k\rceil$ the tuple length grows with the key. For $k=3$
and $m=5n$ it is $3$ for $n\le102$ and $4$ for $103\le n\le819$, so the regime
accessible to a laptop covers one step of $\beta$. \cref{fig:logbeta} shows
the price of one step of $\beta$. From $n=96$ ($\beta=3$) to $n=128$ ($\beta=4$)
the factor $2^k$ in $2^{\beta k}$ multiplies the ciphertext length by $11$, the
encryption time by $15$ and the column count by $62$, so the mean attack time rises
from $0.8$ to $46$ seconds per bit. Within $\beta=4$ the column count stays within a
factor of $9$ of the bound on $|S_{\mathrm{loc}}|$, falling to $3.7$ at $n=512$, and
the attack takes $65$ times the encryption time at $n=128$ and about $30$ times from
$n=256$ on, as at fixed $\beta$. All $21$ ciphertexts of the second run were
decrypted. The C++ port shows the same step: its attack time rises from $0.13$ to
$24$ seconds per bit between $n=96$ and $n=128$, then stays between $18$ and $24$
seconds up to $n=384$ while encryption grows, so the ratio falls from $86$ to $14$.
This range cannot distinguish the polynomial behaviour at each fixed
$\beta$ from the quasi-polynomial bound across steps. The next step, $\beta=5$ from
$n=820$ on, is out of reach of both implementations: the bound on $|S_{\mathrm{loc}}|$
is then about $8\cdot10^7$ columns, a ciphertext can have up to $1.3\cdot10^8$
terms, and the C++ attack at $n=1024$ exceeded a memory budget of $40$\,GB.

\subsection{Levy-dit-Vehel and Perret}\label{sec:exp-lp}

\paragraph{Model.} The field is $\mathbb{F}_q$ with $q\ge 3$, and $T\neq F$ are random
non-zero elements. The report does not state the $q$, $T$ and $F$ of its experiments, so
we test $q\in\{3,5,7,65521\}$. The secret is $y\in\{T,F\}^n$. We use the report's
typical choice of $m=3.5n$ clauses. We reconstruct Hirsch's unpublished \texttt{hgen2}
from the report: clauses are drawn from a balanced bag of literals, clauses falsified
by $y$ are discarded, and no two clauses may share two literals.
Encryption selects $m'$ clauses and multiplies each $p_j$ by its own random polynomial
$h$ of degree at most $2$. The recommended range is $1/4\le m'/m\le 1/2$. We also
test $m'=m$.

The report suggests about $\lg n$ or $\sqrt n$ terms per multiplier. Its ciphertext
sizes are closer to those we obtain with $\ln n$ terms, but do not determine the
sampling rule. At $n=500$, $m'=583$, exactly six terms per multiplier would give at
most $8\cdot583\cdot6+1=27\,985$ terms, fewer than the reported $29\,515$. We test
all three size conventions.

\paragraph{Heuristic candidate selection.} Instead of the generic set of
\cref{sec:lp} we let the ciphertext propose columns. Each $p_j$ is monic with leading monomial $x_ax_bx_c$, the product of its variables.
So the leading monomial of $t\,p_j$ is $t\,x_ax_bx_c$, and every monomial $\mu$ of $c$
proposes the pair $(j,\mu/x_ax_bx_c)$ for every clause $j$ whose variables divide
$\mu$, if the quotient has degree at most $2$. All $m$ clauses are candidates, so the
sender's choice of clauses need not be known. A monomial of degree at most $5$
contains at most $\binom{5}{3}=10$ triples of distinct variables. On a fixed triple,
no two clauses may agree in two signs, by the \texttt{hgen2} rule. The signs on the
first two variables therefore distinguish the clauses, giving at most four per triple
and at most $40$ direct candidate pairs per ciphertext monomial before deduplication.

Cancellation can obscure a leading monomial. If a nonconstant remainder persists,
the implementation performs at most ten repair rounds. For each nonconstant term
$\mu$ of the remainder it considers only clauses sharing a variable with $\mu$ and
adds pairs $(j,t)$ for which $t\,p_j$ contains $\mu$ and $\deg t\le 2$. It then
repeats the reduction. The direct bound does not cover these additional columns.
Nor is repair exhaustive: for $\deg\mu\le 2$, even a disjoint clause can contribute
$\mu$ through the nonzero constant term of $p_j$ in $\mu\,p_j$. The heuristic can
fail to return a constant, but any constant it returns is the plaintext. In our
experiments the direct step usually supplied a sufficient span and repair was rarely
needed. This observation concerns the distributions tested.

\paragraph{Results.} We recovered the plaintext in all $489$ trials. They consist
of two grids with ten trials per setting, and three trials each at
$n\in\{1000,2000,4000\}$ with $q=65521$, $\lg n$ terms and $m'/m=1/3$. The first grid uses $q=65521$,
$n\in\{100,500,550,600\}$, $m'/m\in\{1/4,1/3\}$ and multipliers with about
$\ln n$, $\lg n$ or $\sqrt n$ terms ($240$ trials). The second uses
$q\in\{3,5,7\}$, $n\in\{100,500\}$, $m'/m\in\{1/3,1\}$ and $\lg n$ or $\sqrt n$
terms ($240$ trials). The invocations are listed in the code
repository~\cite{code}. \cref{tab:lp} shows $83$
of these trials on the same hardware. In each row the
mean column count is less than $0.14$ times the mean number of ciphertext terms.
For the displayed rows near the report's benchmarks ($500\le n\le600$ and $m'/m$
in the recommended range up to rounding), mean attack times were below two seconds.
At $n=600$ we used $m'=699$ rather than the report's $700$. The additional test at
$n=500$, $m'=m=1750$, took $3.44$ seconds on average.

The report found that F4 did not finish on the public system at $n=100$. Of the two
single-break attacks of Geiselmann and Steinwandt described in the report,
Levy-dit-Vehel and Perret considered the first inapplicable and tested the second,
the characteristic-term attack, which they judged infeasible for $m'<m$. Our attack
neither computes a Gröbner basis of the public system nor requires the selected
clause indices.

\begin{table}[ht]
  \centering
  \caption{Attack on the scheme of~\cite{LevyPerret2003}, $m=3.5n$. Means over the
    trials, times per ciphertext. ``Columns'' is the number of products $t\,p_j$.}
  \label{tab:lp}
  \begin{tabular}{rrrlrrrrr}
    \toprule
    $q$ & $n$ & $m'$ & terms of $h$ & broken & terms of $c$ & columns & enc.\ [s] & att.\ [s]\\
    \midrule
    65521 & 100 & 116 & $\lg n$ (7) & 10/10 & 6\,413 & 887 & 0.01 & 0.06\\
    65521 & 500 & 583 & $\ln n$ (6) & 10/10 & 27\,932 & 3\,540 & 0.07 & 0.29\\
    65521 & 500 & 583 & $\lg n$ (9) & 10/10 & 41\,861 & 5\,320 & 0.09 & 0.44\\
    65521 & 500 & 437 & $\lg n$ (9) & 10/10 & 31\,398 & 3\,988 & 0.07 & 0.32\\
    65521 & 500 & 583 & $\sqrt n$ (22) & 10/10 & 101\,923 & 13\,010 & 0.21 & 1.09\\
    65521 & 600 & 699 & $\sqrt n$ (24) & 10/10 & 133\,405 & 16\,964 & 0.28 & 1.47\\
    3 & 500 & 583 & $\lg n$ (9) & 10/10 & 41\,802 & 5\,319 & 0.09 & 0.43\\
    3 & 500 & 1750 & $\sqrt n$ (22) & 10/10 & 299\,779 & 39\,010 & 0.63 & 3.44\\
    65521 & 4000 & 4666 & $\lg n$ (12) & 3/3 & 447\,736 & 56\,075 & 1.04 & 5.44\\
    \bottomrule
  \end{tabular}
\end{table}

\subsection{Equilibrium SAT}\label{sec:cho-exp}

\cref{tab:cho} reports key recovery by
\cref{prop:cho} over $\B$ and subsequent decryption with the recovered
key~\cite{code}, not the rank-independent calculation of
\cref{prop:cho-plain}. Methods~2 and~3 share the even-width keys, but only
Method~3 was tested on ciphertexts at these widths. For Method~3 the model selects $2^b$ variables
$y_i$ and gives $y_i$ the count difference $i$ by drawing $i$ clauses that contain the
same literal of $y_i$ and no other selected variable. The remaining clauses avoid the
selected variables. Our ciphertext samples do not enforce the $q$-bit range. We used
the same hardware, $b=4$ for
Method~3 and $b=10$, $e=2^{10}$ for Method~4. Width~8 is an additional experiment
beyond the proposed widths~4 and~5. Every
key was recovered, up to the complement where \cref{prop:cho} allows it,
and every ciphertext was decrypted with the recovered key.

\begin{table}[ht]
  \centering
  \caption{Key recovery for the scheme of~\cite{Cho2025}, $m=20$. Five keys per row and
    ten ciphertexts per key. ``Rank'' is the rank over $\B$, and the time is the mean for
    one key recovery.}
  \label{tab:cho}
  \begin{tabular}{lrrrrrrr}
    \toprule
    method & clause length & $n$ & clauses & rank & keys & ciphertexts & time [s]\\
    \midrule
    3 & 4 & 512 & 5\,120 & 511 & 5/5 & 50/50 & 0.11\\
    3 & 8 & 512 & 2\,560 & 511 & 5/5 & 50/50 & 0.05\\
    4 & 5 & 512 & 4\,096 & 512 & 5/5 & 50/50 & 0.06\\
    3 & 4 & 1024 & 10\,240 & 1023 & 5/5 & 50/50 & 0.24\\
    3 & 8 & 1024 & 5\,120 & 1023 & 5/5 & 50/50 & 0.22\\
    4 & 5 & 1024 & 8\,192 & 1024 & 5/5 & 50/50 & 0.25\\
    \bottomrule
  \end{tabular}
\end{table}

\cref{tab:cho-tbl} uses the lattice model of~\cite{code} with the smallest
stride $s\ge 2$ coprime to $r'$ that keeps the auxiliary columns distinct from the
two initial columns ($s=3$ throughout). This differs from the stride
$\lfloor r'/2\rfloor-1$ in Supplementary Note~3 of~\cite{Cho2026}. The ciphertext
samples omit the $q$-bit rejection condition and hence do not reproduce the exact
encryption distribution. This omission does not affect the public-key ranks.
Every sampled key was recovered up to the stated symmetry, with rank $n$ for odd
$w$ and $n-1$ for even $w$, and every sampled ciphertext was decrypted.

\begin{table}[ht]
  \centering
  \caption{Key recovery for the lattice keys of~\cite{Cho2026}. Five keys per row and
    ten ciphertexts per key. Odd widths use Method~4 with $e=2^{10}$ ($e=2^9$ for $w=3$
    at $n=256$), even widths Method~3 with $b=4$. The paper uses $t=4$ for $w=5$,
    $t=5$ for $w=4$ and $t=2$ for its $w=3$ experiments. We chose $t=4$ for $w=6$.
    Rank over $\B$, mean time for one key recovery.}
  \label{tab:cho-tbl}
  \begin{tabular}{rrrrrrrrr}
    \toprule
    $w$ & $t$ & torus & $n$ & clauses & rank & keys & ciphertexts & time [s]\\
    \midrule
    5 & 4 & $16\times16$ & 256 & 2\,048 & 256 & 5/5 & 50/50 & 0.03\\
    4 & 5 & $16\times16$ & 256 & 2\,560 & 255 & 5/5 & 50/50 & 0.03\\
    3 & 2 & $16\times16$ & 256 & 1\,024 & 256 & 5/5 & 50/50 & 0.01\\
    6 & 4 & $16\times16$ & 256 & 2\,048 & 255 & 5/5 & 50/50 & 0.03\\
    5 & 4 & $16\times32$ & 512 & 4\,096 & 512 & 5/5 & 50/50 & 0.06\\
    4 & 5 & $16\times32$ & 512 & 5\,120 & 511 & 5/5 & 50/50 & 0.06\\
    3 & 2 & $16\times32$ & 512 & 2\,048 & 512 & 5/5 & 50/50 & 0.01\\
    6 & 4 & $16\times32$ & 512 & 4\,096 & 511 & 5/5 & 50/50 & 0.07\\
    5 & 4 & $32\times32$ & 1024 & 8\,192 & 1024 & 5/5 & 50/50 & 0.25\\
    4 & 5 & $32\times32$ & 1024 & 10\,240 & 1023 & 5/5 & 50/50 & 0.26\\
    3 & 2 & $32\times32$ & 1024 & 4\,096 & 1024 & 5/5 & 50/50 & 0.05\\
    6 & 4 & $32\times32$ & 1024 & 8\,192 & 1023 & 5/5 & 50/50 & 0.31\\
    \bottomrule
  \end{tabular}
\end{table}

\subsection{Security level}\label{sec:seclevel}

A scheme at the $128$-bit level, such as RSA with a $3072$-bit
modulus~\cite{NIST80057}, makes the best known attack about $2^{128}$ operations,
while encryption takes a fraction of a millisecond. For the SAT-based schemes the measured attack costs a
small constant multiple of encryption: $6$ to $38$ times for kryptoSAT at fixed
$\beta$ (\cref{sec:scaling}) and about $5$ times for the scheme of Levy-dit-Vehel and
Perret (\cref{tab:lp}). A larger key raises both costs alike. Extrapolating the
measured power laws, an attack cost of $2^{128}$ cycles would need keys with $n$ of
the order of $2^{90}$ variables for kryptoSAT ($2$ seconds, about $2^{33}$ cycles, at
$n=2^{10}$ and $\beta=3$, growing like $n^{1.2}$) and likewise for Levy-dit-Vehel and
Perret, and $n\approx2^{42}$ for equilibrium SAT, whose key recovery is a single
Gaussian elimination of about $2^{33}$ bit operations at $n=2^{10}$ with cubic growth.
Encryption at such sizes would itself cost nearly $2^{128}$ operations, so no usable
parameter choice reaches a modern security level. This rests on heuristic attacks.
For kryptoSAT with logarithmic tuple length the proved bound is only quasi-polynomial
(\cref{sec:logbeta}).

\section{Identification and signatures}\label{sec:sig}

Version v2 of the kryptoSAT paper~\cite{Schmittner2015} adds an identification scheme
and, by the Fiat--Shamir heuristic~\cite{FiatShamir1987}, a signature scheme. Version v1
has neither, and v3 only clarifies that the $i$-th hash bit selects the challenge of
round $i$. Both schemes use the key pair of \cref{sec:scheme}, in its notation, but not
the encryption~\eqref{eq:enc}. A signature is not an element of
$y+(\nc_1,\ldots,\nc_m)$, so the attack of \cref{sec:attack} says nothing about it, and
this section stands apart from the rest of the paper.

The protocol follows Blum's zero-knowledge proof for Hamiltonicity~\cite{Blum1987},
rewritten for a satisfying assignment. Alice commits to a randomly relabelled copy of
$\pub$, and Bob asks her to reveal either the relabelling or a satisfying assignment of
the copy. How Alice commits to the copy and what exactly she reveals are essential parts
of the protocol, and the 2015 text is vague on precisely these points. Read naively, it
discloses a satisfying assignment in a single round (\cref{sec:sig-2015}). We therefore
state the protocol with all its messages (\cref{sec:sig-protocol}), prove that it is
special sound and determine what it discloses (\cref{sec:sig-zk}). With all details in
place a round no longer reveals a witness, but the protocol is still not
zero-knowledge. \Cref{sec:sig-fs} turns to the signatures. A reference implementation
is part of~\cite{code}.

\subsection{The protocol}\label{sec:sig-protocol}

Let $L_{i,a}=x_{I(i,a)}\oplus s(i,a)$ denote the literal at position $a$ of clause $c_i$.
A \emph{commitment} to a bit string $\omega$ is a salted hash $H(\rho\,\|\,\omega)$ with a
fresh random salt $\rho$, and opening it means revealing $\omega$ and $\rho$. The salt is
essential, since a committed literal takes only $2n$ values. A literal $x_w\oplus\eta$ is
encoded as the bit string $\langle w,\eta\rangle$: the index $w$ in binary with
$\lceil\log_2(n+1)\rceil$ bits, followed by the sign bit $\eta$. Each of the $\kappa$ rounds
proceeds as follows.
\begin{enumerate}[label=\arabic*.]
\item Alice draws a uniform permutation $\sigma\in S_n$ of the variable indices
  (unrelated to the tuple permutation of~\eqref{eq:enc}), a uniform flip vector
  $\theta\in\B^n$, a uniform permutation $\pi\in S_m$ of the clauses and uniform
  permutations $\tau_1,\ldots,\tau_m\in S_k$ of the positions within each clause. She
  sets $\phi(x)=\sigma(x)\oplus \theta$, where $\sigma(x)_{\sigma(v)}=x_v$, and computes
  $\xi=\phi^{-1}(\priv)$ and the pulled-back literals $\phi^*L_{i,a}=L_{i,a}\circ\phi$
  (see~\eqref{eq:pullback} below). She places $\phi^*L_{i,a}$ in slot
  $(\pi(i),\tau_i(a))$ of an $m\times k$ array $(\ell_{j,b})$. Row $j$ of this array, the
  relabelled clause $\pi^{-1}(j)$ with its literals permuted, is called a \emph{slot
  clause}. Alice sends the $1+km$ hashes
  \[
    C_0=H(\rho_0\,\|\,\xi),\qquad
    C_{j,b}=H\bigl(\rho_{j,b}\,\|\,\langle\ell_{j,b}\rangle\bigr)\quad
    (1\le j\le m,\ 1\le b\le k),
  \]
  the $C_{j,b}$ row by row, and nothing else. (The 2015 text writes $f$ for the map. We
  write $\phi$ and $\theta$ because $f_j$ and $s$ denote the generators and the clause
  signs.)
\item Bob asks Alice to open either
  \begin{enumerate}[label=\arabic{enumi}\alph*)]
  \item $\sigma$, $\theta$, $\pi$, $\tau_1,\ldots,\tau_m$ and the salts $\rho_{j,b}$. Bob
    recomputes every $\ell_{j,b}$ from $\pub$ and checks every $C_{j,b}$, or
  \item $C_0$ and, in every slot clause $j$, one commitment $C_{j,b_j}$ whose literal is
    true at $\xi$, chosen by Alice at random among those. Bob checks the openings and
    the truth values.
  \end{enumerate}
\end{enumerate}
The two branches have different roles. Branch~2a) checks that Alice has played
honestly, i.e.\ that the committed array is $\pub$ relabelled by a permutation with flip
and shuffled. A prover who commits to anything else is caught there. Branch~2b) is the
actual proof of knowledge: Alice shows that she knows a satisfying assignment of the
committed formula. The relabelling, which stays hidden in this branch, is meant to keep
that assignment and the opened slots unrelated to $\priv$ and to the public positions.
Neither branch proves anything on its own, since a prover without a witness can prepare
for either one. Soundness comes from Bob's random choice between them.

\paragraph{Pulled-back literals.} For $\phi=\sigma\oplus \theta$ we have
$(\phi^*x_u)(x)=\phi(x)_u=x_{\sigma^{-1}(u)}\oplus \theta_u$, hence
\begin{equation}\label{eq:pullback}
  \phi^*L_{i,a} = x_{\sigma^{-1}(I(i,a))}\oplus \theta_{I(i,a)}\oplus s(i,a).
\end{equation}
A pulled-back literal is again a literal: the variable is renamed by $\sigma^{-1}$ and
the sign flipped by $\theta$. Likewise $\xi=\sigma^{-1}(\priv\oplus \theta)$, i.e.\
$\xi_{\sigma^{-1}(u)}=\priv_u\oplus \theta_u$. Therefore $(\phi^*L)(\xi)=L(\priv)$ for every
literal $L$, and $\xi$ is uniform on $\B^n$ and independent of $\priv$. The 2015 text
allows any invertible $f:\B^n\to\B^n$, but the maps $\sigma\oplus\theta$ are exactly the
bijections of $\B^n$ that map every literal to a literal (the symmetries of the
hypercube). For any other $f$ some $f^*L_{i,a}$ is not a literal, so the committed
object is no longer a $k$-CNF of the same shape, and in general it has no description of
polynomial size. Permutations with flips are therefore the natural choice, not merely an
example. The permutation conceals which public variable a renamed variable stands for,
and the flip conceals its value under $\priv$ (under a pure permutation, $\xi$ has the
Hamming weight of $\priv$, the leak the 2015 paper names). A round costs $O(n)$ to draw
$\phi$ and compute $\xi$ and $O(km)$ to relabel, shuffle and commit to the formula.

\paragraph{Example.} Take the toy key~\eqref{eq:toy}, the cyclic permutation
$\sigma(v)=v+1$ (with $\sigma(7)=1$) and the flip vector $\theta=(1,0,1,0,0,1,0)$. Then
$\xi=\phi^{-1}(\priv)=(1,1,0,1,1,0,0)$ and, by~\eqref{eq:pullback},
\[
  \phi^*(\pub)=(x_7\vee\neg x_1\vee x_2)\wedge(x_7\vee x_3\vee x_4)\wedge
  (\neg x_7\vee\neg x_5\vee x_6)
\]
in the public order. Alice draws $\pi=(1\,2\,3)$, i.e.\ $\pi(1)=2$, $\pi(2)=3$, $\pi(3)=1$,
the cyclic shift $\tau_1=(1\,2\,3)$, the identity $\tau_2$ and the transposition
$\tau_3=(1\,2)$. Her array of slot clauses is
\[
  (\ell_{j,b})=
  \begin{pmatrix}
    \neg x_5 & \neg x_7 & x_6\\
    x_2 & x_7 & \neg x_1\\
    x_7 & x_3 & x_4
  \end{pmatrix}.
\]
With $3$-bit indices, slot $(1,2)$ holds $\neg x_7=x_7\oplus1$, encoded as
$\langle7,1\rangle=111\,1$, so Alice sends $C_{1,2}=H(\rho_{1,2}\,\|\,1111)$. Together with
$C_0=H(\rho_0\,\|\,1101100)$ and the eight other literal commitments, she sends ten
hashes. In branch~2a) she opens $\sigma$, $\theta$, $\pi$, the $\tau_i$ and the nine salts
$\rho_{j,b}$, and Bob recomputes the array from $\pub$. In branch~2b) she opens $C_0$ and
the only true literal of each slot clause, $C_{1,2}$, $C_{2,1}$ and $C_{3,3}$, i.e.\
$\neg x_7$, $x_2$ and $x_4$. Bob checks that they are true at $\xi$.

\subsection{Soundness and disclosure}\label{sec:sig-zk}

\paragraph{Completeness and soundness.} An honest prover can answer either challenge,
since every clause has a literal true under $\priv$ and $(\phi^*L)(\xi)=L(\priv)$. Assume
that the commitments are binding, which holds if $H$ is collision resistant. Suppose
Alice can answer both challenges for the same commitments. Branch~2a) shows that slot
$(\pi(i),\tau_i(a))$ holds $\phi^*L_{i,a}$ for a permutation with flip $\phi$, and
branch~2b) gives $\xi$ and, for every $i$, a position $a_i$ with
$(\phi^*L_{i,a_i})(\xi)=L_{i,a_i}(\phi(\xi))=1$. Hence $\phi(\xi)$ satisfies $\pub$. The protocol
is thus special sound with two challenges: from two accepting transcripts with different
challenges one computes a satisfying assignment, which need not be $\priv$. A prover who
cannot find one passes a round with probability at most $1/2$ and $\kappa$ rounds with
probability at most $2^{-\kappa}$, as the 2015 paper states.

\paragraph{Disclosure.} Branch~2a) opens only $\sigma$, $\theta$, $\pi$, the $\tau_i$ and salts,
all drawn independently of $\priv$, and literals that Bob computes from $\pub$ himself.
Anyone can produce this view by running step~1 on $\pub$ with an arbitrary $\xi$ behind
the unopened, hiding commitment $C_0$. Branch~2b) must keep $\phi$ hidden, since
$\phi(\xi)=\priv$. Its view consists of the uniform $\xi$ and $m$ opened literals
$x_{w_j}\oplus\eta_j$ at slots $(j,b_j)$, one per slot clause. The signs
$\eta_j=1\oplus\xi_{w_j}$ are determined by $\xi$, the $b_j$ are uniform because the $\tau_i$
are, and since $\pi$ and $\sigma$ are uniform, the names $w_j$ are a uniformly relabelled
copy of $i\mapsto I(i,a_i)$ in uniformly random order. What remains is the
\emph{selection profile}: the multiset of the numbers of slot clauses in which each
renamed variable is opened. In our implementation at $n=1024$, $m=5n$, the largest of
these numbers are about $12$. Unlike the opened Hamiltonian cycle in Blum's protocol,
which always has the same shape, the profile depends on the witness, and no rule for
choosing the opened literals avoids this.

\begin{proposition}[the protocol is not zero-knowledge]\label{prop:profile}
  There are public keys with two satisfying assignments whose branch-2b) views are
  perfectly distinguishable, whatever rule Alice uses to choose the opened literals.
  Hence the protocol is neither witness indistinguishable nor honest-verifier
  zero-knowledge.
\end{proposition}
\begin{proof}
  Let $k=3$, $n=5$ and $\pub=(x_1\vee x_2\vee x_3)\wedge(x_1\vee x_4\vee x_5)$. Under the
  witness $(1,0,0,0,0)$ the only true literal of either clause is $x_1$, so in branch~2b)
  Alice opens the same renamed variable in both slot clauses. Under $(0,1,0,1,0)$ the
  only true literals are $x_2$ and $x_4$, so she opens two different renamed variables.
  Bob tells the two cases apart by comparing the two opened names. A simulator that
  produced, from $\pub$ alone, views indistinguishable from the real ones under either
  witness would make these two views indistinguishable from each other.
\end{proof}

The example is tiny, but the effect is generic. A planted key at $m=5n$ has about
$e^{-15/7}n$ flippable variables (\cref{sec:scheme}). Flipping such a variable $u$ in
$\priv$ gives a second witness, which changes the true literals of every clause
containing $u$ and with them, in general, the distribution of the profile. The profile
thus tells, in principle, which of these witnesses Alice holds. We have not measured how
many rounds this takes for random keys, and we do not see how it would help to find
\emph{any} witness, which is all an impersonator needs. The protocol therefore leaks
information about $\priv$ beyond $\pub$, but we know no attack that uses this leak.
Independently of this leak, the protocol is only as secure as it is hard to find a
satisfying assignment of a naively planted formula (\cref{sec:keys}).

\subsection{The 2015 text}\label{sec:sig-2015}

The 2015 text has neither $\pi$ nor the $\tau_i$. It describes the
commitment to $f^*(\pub)$ as ``committing to each literal in the pull back of the form,
i.e.\ to each $f^*(x_{I(1,1)}),\allowbreak f^*(x_{I(1,2)}),\allowbreak \ldots,\allowbreak f^*(x_{I(m,k)})$'', and branch~2b) as
revealing $f^{-1}(\priv)$ together with the set of the $f^*(x_{I(i,a_i)})$. Two details
of this description are imprecise. First, the committed objects are written without the
signs $s(i,a)$. Taken literally, unsigned variables need not allow an honest opening:
the all-zero assignment satisfies $\neg x_1\lor\neg x_2\lor\neg x_3$, yet none of the
three variables is true. The intended objects are the signed literals $\phi^*L_{i,a}$.
Second, the commitments are listed in the order of the public positions, and the text
does not say that this order is hidden. The purpose of $f$, to conceal which public
variable each committed literal comes from, requires that it is hidden, and the protocol
of \cref{sec:sig-protocol} makes this explicit.

The order matters. If the commitments are sent in the order of the public positions
($\pi$ and all $\tau_i$ the identity), the commitment Alice opens in clause $i$ sits at
position $(i,a_i)$, so Bob knows that it is the pull-back of the public literal
$L_{i,a_i}$. Alice opened it because it is true at $\xi$, so
$L_{i,a_i}(\priv)=(\phi^*L_{i,a_i})(\xi)=1$, and Bob reads off
$\priv_{I(i,a_i)}=1\oplus s(i,a_i)$ for every $i$. This partial assignment makes a literal
of every clause true, so every completion of it satisfies $\pub$: one naive round
discloses a witness. Neither $\sigma$ nor $\theta$ enters. In a single round for each of three
keys at $n=1024$, between $6$ and $15$ variables remained unopened. Hiding only the
positions within each clause ($\pi$ the identity, uniform $\tau_i$) does not suffice either.
If the renamed variable $w$ is opened in the clauses $i$ and $i'$, then $\sigma(w)$ lies in
the variable sets of both public clauses, and for random clauses their intersection is
generically a single variable $u$. The sign of $u$ in $c_i$ then gives $\priv_u$ as before.
At $n=1024$, $m=5n$ this identified $1016$ of the $1024$ variables per round on average
(three keys), and the recovered partial assignments again satisfied $\pub$. Only the
clause permutation $\pi$ breaks the link between slots and public clauses.

In the example of \cref{sec:sig-protocol}, the ordered list would show Bob the three
opened literals at the positions $(1,3)$, $(2,3)$ and $(3,1)$, which hold $\neg x_3$, $x_5$
and $x_1$ in $\pub$. He concludes $x_3=0$, $x_5=1$ and $x_1=1$, and every completion of this
partial assignment satisfies $\pub$, whatever the other four variables are.

\subsection{Signatures}\label{sec:sig-fs}

The Fiat--Shamir transform replaces Bob by a hash $\mathcal H:\B^*\to\B^\kappa$. Alice runs
the first step of $\kappa$ rounds with independent maps $\phi_1,\ldots,\phi_\kappa$, collects
the commitments in $C$, computes $\varepsilon=\mathcal H(\text{document}\,\|\,C)$ and opens
round $r$ as in branch~2a) if $\varepsilon_r=0$ and as in~2b) if $\varepsilon_r=1$. The signature is
$C$ together with the openings, and the verifier recomputes $\varepsilon$ and checks each
round. (The 2015 text writes $f^*(\pub)$ for $\phi_r^*(\pub)$ in the first step.) The
transform inherits the soundness above in the random-oracle model. As specified, $C$
holds $\kappa(km+1)$ hashes, about $60$\,MiB at the default parameters with $\kappa=128$ and
$256$-bit hashes.

With ordered commitments, modelling the challenge bits as independent and uniform, a
signature contains a branch-2b) round with probability $1-2^{-\kappa}$. By
\cref{sec:sig-2015}, a single honestly generated signature then yields a witness with
which anyone can sign new messages. With hidden slots no such extraction is known, but
the usual security argument for Fiat--Shamir signatures does not apply either. It simulates the
signer with the honest-verifier simulator of the identification protocol, which by
\cref{prop:profile} does not exist. Each signature discloses about $\kappa/2$ selection
profiles, and whether these help to forge is open.

\section{Outlook: open directions for SAT-based encryption}\label{sec:outlook}

The attacks of \cref{sec:attack} exploit exact representations with few
public candidate products and publicly known counts. Avoiding them leaves several
questions about how a SAT-based scheme would have to choose its multipliers, noise,
keys and predicate.

\subsection{Hiding the multipliers}\label{sec:multipliers}

Can sparse, high-degree multipliers in a
noise-free scheme resist linear algebra even when the generators are monic clause
products? Hiding the exact supports is insufficient: any efficiently constructed
small span containing the masking polynomial will do. Conversely, the practical
reductions of \cref{sec:experiments} do not prove that
such a span can always be found. Even for kryptoSAT with $\beta=\lceil\log_2(m)/k\rceil$ and
fixed $k$, the quasi-polynomial upper bound leaves open a polynomial-time attack.

\paragraph{A design heuristic.} The two Polly Cracker schemes of \cref{sec:then}
choose opposite multipliers. kryptoSAT uses dense multipliers on the few variables
of the tuple mates. In an expanded representation, writing a dense multiplier
already costs at least its number of terms, and the restriction to few variables
yields the tuple-free bound of \cref{prop:struct}. Levy-dit-Vehel and Perret use
sparse quadratic multipliers, which are cheap to write even though their ambient
space is large, but the surviving leading terms of the products then point to the
columns (\cref{sec:exp-lp}). Neither observation extends to a general claim about
visibility: collisions depend on the joint distribution of generators and
multipliers, and a succinct circuit can represent exponentially many terms.

These examples suggest asking whether one can arrange cancellations that prevent
inference of a small sufficient span while keeping encryption efficient. Hiding the
original multipliers alone would not suffice. Even when the universal matrix is
polynomial in size, its cost may differ substantially from that of encryption.
For example, at $k=3$, $n=1024$, $\alpha=m=5n$ and $\beta=4$, the generic and
tuple-free column bounds are about $2^{84}$ and $2^{56}$, respectively, whereas the
expanded ciphertext has at most $1+\alpha 2^{\beta k}\approx 2^{24}$ terms.
These bounds give no lower bound on the cost of finding a smaller span.

\subsection{Noise}

Albrecht et al.~\cite{Albrecht2011} give noisy constructions
with IND-CPA security under their noisy ideal-membership assumptions and parameter
restrictions, including odd characteristic. Their result does not directly apply
to the Boolean ring of kryptoSAT. For decryption by evaluation of a single bit,
an additive error must vanish at the secret assignment with high probability.
Can a public encryptor achieve this while defeating the span test on fresh
ciphertexts? Discarding terms only after homomorphic multiplication does not
address this question.

\subsection{Planted keys}\label{sec:keys}

The ciphertext attacks of \cref{sec:attack} do not use the distribution of the
planted key, and they would equally decrypt under keys that are hard to find. As long
as no SAT-based encryption resists them, generating hard keys is therefore a secondary
question. The key distribution matters for the private key itself, and hence for
identification (\cref{sec:sig}), where \emph{any} satisfying assignment serves as a
witness. Any SAT-based scheme therefore needs a key generator whose instances are hard
to solve, and preferably have a unique solution. Naive planting provides neither
(\cref{sec:scheme}). Uniqueness as such is no obstacle to hardness: by Valiant and
Vazirani~\cite{ValiantVazirani1986}, SAT reduces under randomised reductions to
instances with at most one solution. The difficulty lies in sampling such instances
together with their solution.

We know of no survey of generators for hard satisfiable instances with a unique
solution. Horiyama et al.~\cite{Horiyama2023} state that no general method is known,
and Žnidarič~\cite{Znidaric2005} lists the approaches for $3$-SAT. For planted
ensembles in general see the review~\cite{ZdeborovaKrzakala2016}. The proposals fall
into a few groups.
\begin{itemize}[leftmargin=*]
\item \emph{Reweighted planting.} Choosing clauses by the number of literals the
  planted assignment satisfies removes the literal bias: planting an assignment
  together with its complement~\cite{AchlioptasJiaMoore2005}, balanced or deceptive
  $q$-hidden formulas~\cite{JiaMooreStrain2005}, the related generators of Barthel et
  al.~\cite{Barthel2002}, and quiet planting~\cite{KrzakalaZdeborova2009,KrzakalaMezardZdeborova2014,Ahmadi2026}.
  These aim at hardness, not uniqueness, and at constant density they leave many
  solutions. Quiet planting transfers asymptotic high-probability properties of random
  formulas, not their distribution. For width three it is rigorous below density
  $\approx2.574$ (second moment) and predicted below the condensation point
  $\approx2.991$ (cavity method)~\cite{KrzakalaMezardZdeborova2014}, both below the
  density $5$ of kryptoSAT.
\item \emph{Locked constraints.} In locked constraint satisfaction problems every
  solution is an isolated point, and their clustered phase is hard for all algorithms
  tested~\cite{ZdeborovaMezard2008}. In the planted ensemble a range of densities gives
  instances that are hard and have a single solution, or a complementary pair, with high
  probability~\cite{ZdeborovaKrzakala2011}. This is the closest match to the
  requirements of a key generator, but the predicates are not $k$-clauses and the
  hardness evidence is heuristic.
\item \emph{Forced satisfiable CSPs.} Model RB has domains growing with $n$ and an exact
  satisfiability threshold, and forcing a solution there yields hard satisfiable
  instances~\cite{XuRB2007}.
\item \emph{Encoded problems.} Encodings of factoring~\cite{HorieWatanabe1997,Hen2026}
  or of Latin squares give instances with one or a few known solutions. Their density
  grows with $n$~\cite{Znidaric2005}, and their hardness is that of the source
  problem. For factoring this rules out post-quantum use.
\item \emph{Filtering.} Discarding random formulas with more than one solution gives
  single-solution instances that appear harder than random $3$-SAT at the threshold,
  but only for small $n$, since the acceptance probability decays exponentially~\cite{Znidaric2005}.
\item \emph{Structured planting.} Cho's toroidal lattices~\cite{Cho2026} are designed
  to suppress all solutions of the equilibrium predicate other than the planted pair,
  under an independence assumption. Because that predicate fixes the number of true
  literals, these keys are nevertheless recovered by linear algebra
  (\cref{sec:cho-attack,sec:cho-exp}). Uniqueness alone does not make a solution
  hard to find.
\end{itemize}
None of these generators was designed for cryptography, and none changes the
ciphertext attack of \cref{sec:attack}, which needs only a common zero of the public
equations.

Evidence that a planted solution is hard to find comes mainly from restricted models
of computation. Feldman, Perkins and Vempala~\cite{FPV2015} prove statistical query
lower bounds for planted $k$-SAT and relate them to Goldreich's candidate one-way
function, which evaluates a fixed predicate on small subsets of the input bits. Such
bounds concern distinguishing distributions and are not by themselves key-recovery
lower bounds. Public key encryption from local functions rests on assumptions other
than satisfiability: noisy sparse linear equations, planted small neighbourhoods and
local pseudorandom generators~\cite{ABW2010}, Goldreich's generator with planted
hyperloops~\cite{BKR2023}, and constant-noise $k$XOR or the XOR-MAJ predicate with
planted-hypergraph conjectures~\cite{HairSahai2026}. The last two prove low-degree
lower bounds and separate nonlinearity in the predicate from explicitly added noise.
Can one combine such evidence against finding any satisfying assignment, for instance
the statistical query bounds of~\cite{FPV2015,Ahmadi2026}, with a unique solution and
an encoding for which plaintext recovery is also hard?

\subsection{Choosing a predicate}

The algebraic attacks of Applebaum and Lovett on random local
functions, as summarized by Hair and Sahai~\cite{HairSahai2026}, suggest examining low-degree polynomials
that vanish on the accepted or rejected inputs. If a clause accepts counts in
$W$, then $\prod_{w\in W}(\ell-w)$ vanishes on its accepted inputs, where $\ell$
counts true literals over $\mathbb Q$, so $|W|$ bounds the minimal degree of such
a polynomial from above. For equilibrium SAT
it is the \emph{publicly specified exact count} that gives a linear equation.
Can one remove marginal bias without exposing useful low-degree equations in
both the key and the ciphertext?

According to Hair and Sahai~\cite{HairSahai2026}, these attacks apply to random
local functions with $n^s$ outputs when the exponent $s$ is large relative to the
predicate, and they exploit, among other properties, low-degree polynomials that
vanish on one fiber of the predicate (annihilators). For OR, a coordinate
vanishes on the unique false input, not on all satisfying inputs. By contrast, a
published equilibrium count gives an affine equation over $\mathbb Q$ satisfied by
every admissible assignment to that clause. Their setting concerns random local
functions with $n^s$ outputs and does not directly apply to $m=5n$ clauses, and our
linear systems come from the representation of the ciphertext instead.

\subsection{Identification and signatures}

The protocol of \cref{sec:sig} with shuffled slots is special sound but not
zero-knowledge (\cref{prop:profile}). The opened literals carry the names of renamed
variables, and which slot clauses share a name depends on the witness. No rule for
choosing the opened literals avoids this, so a zero-knowledge variant must hide the
names, for instance by committing to every literal occurrence separately and adding a
challenge that checks the consistency of the occurrences. Generic zero-knowledge
proofs for NP~\cite{Blum1987,IKOS2007} apply to the same key pair. Is there a direct
protocol in the style of \cref{sec:sig}, with $O(km)$ work per round, that is
zero-knowledge? Only
then can its Fiat--Shamir transform~\cite{FiatShamir1987} be assessed, and only on top
of keys for which finding any satisfying assignment is hard (\cref{sec:keys}).

\section{Conclusion}

The public equations serve two different purposes. Their secret common zero
ensures that decryption is correct. A bounded representation of the masking
polynomial lets anyone decrypt by linear algebra. For kryptoSAT at constant
clause width and tuple length, and for the SAT-based Polly Cracker of
Levy-dit-Vehel and Perret, the latter argument applies without recovering the
sender's choices. The smaller systems used in the experiments are practical
shortcuts, not prerequisites for the polynomial-time results.

Cho's count encodings make the distinction especially clear. Even if the public
equations leave many possible keys, they determine the message in Methods~2--4,
for exactly transmitted counts and with public group labels in Method~4. In Method~3 they determine the square of
the nonnegative message. The ranks observed in our experiments explain the
additional success of key recovery, not the failure of confidentiality.

Changing the distribution of planted keys therefore cannot protect these exact
encodings. Nor can truncating later homomorphic products protect fresh kryptoSAT
ciphertexts. Whether the intended result can be recovered from a truncated output
alone is a separate question. The identification protocol is separate again. With
ordered commitments one assignment-reveal round discloses a witness, and even with hidden
slots the protocol is special sound but not zero-knowledge. Both follow from which
literals are opened, not from the ciphertext equations.

The propositions concern the schemes as specified, with the interpretations stated
where the specifications are ambiguous. The experiments test our reconstructions of
the schemes and of their generators, which in places had to fill gaps in the
sources. Their success rates support, but do not replace, the proved statements.

\paragraph{Practical consequences.} For practical use the results are
unambiguous. Fresh kryptoSAT ciphertexts at the 2015 parameters and at the larger
keys suggested in v2 and v3 are decrypted from the public key alone, and so are
ciphertexts of the scheme of Levy-dit-Vehel and Perret at the parameters of its
report. Cho's Methods~2--4 and their topology-induced counterparts are decrypted in
polynomial time under the stated assumptions on counts and group labels, and every
sampled key was recovered. The measured attack cost grows like the encryption cost,
so larger keys do not help (\cref{sec:seclevel}). None of these encryption schemes
should therefore be used, in its published form, to protect confidential data. The
kryptoSAT identification and signature schemes should not be used either. With
ordered commitments a single signature almost always discloses a signing key. With
hidden slots the protocol lacks the zero-knowledge property on which the usual
security argument for its signatures rests. These conclusions concern the
constructions. The ideas behind them remain useful starting points for the open
questions of \cref{sec:outlook}.

\paragraph{Code availability.} The attack, the reference model of the scheme, tests and
the experiment script are published with this paper in~\cite{code}. The models of the
schemes of Cho~\cite{Cho2025,Cho2026} are included solely to test the attack.

\paragraph{Use of AI tools.} The literature survey, the attack implementation and the
drafting of the text were carried out with the help of an AI assistant (Claude Opus~5.5,
Anthropic). The author checked the results and is responsible for the content.

\end{document}